%% file: main.tex
\documentclass[acmsmall,nonacm]{acmart}

\AtBeginDocument{%
  }

\setcopyright{acmlicensed}
\copyrightyear{2027}
\acmYear{2027}
\acmDOI{XXXXXXX.XXXXXXX}
\acmJournal{TOSEM}
\acmVolume{X}
\acmNumber{X}
\acmArticle{X}
\acmMonth{0} 

\usepackage{xcolor}
\usepackage[normalem]{ulem} 
\usepackage{xspace}
\usepackage{enumitem}
\usepackage{multirow}
\usepackage{booktabs}
\usepackage{tabularx}
\usepackage{pifont}
\usepackage{wasysym} 
\usepackage[skins]{tcolorbox}
\usepackage{subcaption}
\definecolor{todored}{RGB}{192,0,0}
\newcommand{\todo}[1]{\textcolor{black}{#1}}
\newcommand{\cyh}[1]{\textcolor{black}{#1}}

\newcommand{\code}[1]{\texttt{#1}}
\newcommand{\ie}[0]{\textit{i.e.,}\xspace}
\newcommand{\eg}[0]{\textit{e.g.,}\xspace}

\newcommand{\circled}[1]{\ding{\numexpr171+#1\relax}}
\usepackage{microtype}

\makeatletter
\patchcmd{\hyxmp@parse@acmart}
  {\begingroup}
  {\begingroup\let\and\relax}
  {}
  {\PackageWarning{DriftKaller}{Could not apply hyperxmp author-parser compatibility fix}}
\makeatother

\newcolumntype{C}[1]{>{\centering\arraybackslash}p{#1}}
\newcommand{\tool}{\textsc{DriftKaller}\xspace}

\begin{document}

\title{\tool: Drift-Aware PoC Migration to Downstream Linux Kernels}

\author{Kun Hu}
\email{huk23@m.fudan.edu.cn}
\affiliation{
  \department{College of Computer Science and Artificial Intelligence}
  \institution{Fudan University}
  \city{Shanghai}
  \country{China}
}

\author{Nan Yang}
\email{nyang26@m.fudan.edu.cn}
\affiliation{
  \department{College of Computer Science and Artificial Intelligence}
  \institution{Fudan University}
  \city{Shanghai}
  \country{China}
}

\author{Yiheng Cao}
\email{caoyh23@m.fudan.edu.cn}
\affiliation{
  \department{College of Computer Science and Artificial Intelligence}
  \institution{Fudan University}
  \city{Shanghai}
  \country{China}
}

\author{Xin Hu}
\email{xhu26@m.fudan.edu.cn}
\affiliation{
  \department{College of Computer Science and Artificial Intelligence}
  \institution{Fudan University}
  \city{Shanghai}
  \country{China}
}

\author{Fuhui Yang}
\email{26213050427@m.fudan.edu.cn}
\affiliation{
  \department{College of Computer Science and Artificial Intelligence}
  \institution{Fudan University}
  \city{Shanghai}
  \country{China}
}

\author{Bihuan Chen}
\authornote{Bihuan Chen is the corresponding author.}
\email{bhchen@fudan.edu.cn}
\affiliation{
  \department{College of Computer Science and Artificial Intelligence}
  \institution{Fudan University}
  \city{Shanghai}
  \country{China}
}

\author{Susheng Wu}
\email{scwu24@m.fudan.edu.cn}
\affiliation{
  \department{College of Computer Science and Artificial Intelligence}
  \institution{Fudan University}
  \city{Shanghai}
  \country{China}
}

\author{You Lu}
\email{ylu24@m.fudan.edu.cn}
\affiliation{
  \department{College of Computer Science and Artificial Intelligence}
  \institution{Fudan University}
  \city{Shanghai}
  \country{China}
}

\author{Qicai Chen}
\email{qcchen23@m.fudan.edu.cn}
\affiliation{
  \department{College of Computer Science and Artificial Intelligence}
  \institution{Fudan University}
  \city{Shanghai}
  \country{China}
}

\author{Yiheng Huang}
\email{yihenghuang23@m.fudan.edu.cn}
\affiliation{
  \department{College of Computer Science and Artificial Intelligence}
  \institution{Fudan University}
  \city{Shanghai}
  \country{China}
}

\author{Zhuotong Zhou}
\email{zhouzt23@m.fudan.edu.cn}
\affiliation{
  \department{College of Computer Science and Artificial Intelligence}
  \institution{Fudan University}
  \city{Shanghai}
  \country{China}
}

\author{Wenyun Zhao}
\email{wyzhao@fudan.edu.cn}
\affiliation{
  \department{College of Computer Science and Artificial Intelligence}
  \institution{Fudan University}
  \city{Shanghai}
  \country{China}
}

\renewcommand{\shortauthors}{Hu et al.}

\begin{abstract}
  \input{src/ch00-abstract}
\end{abstract}

\ccsdesc[500]{Software and its engineering~Software verification and validation}
\ccsdesc[500]{Security and privacy~Operating systems security}

\keywords{Linux distributions, kernel vulnerabilities, PoC migration}

\maketitle

\input{src/ch01-introduction}
\input{src/ch02-related-work}
\input{src/ch03-preliminary}

\input{src/ch03-motivating-example1}
\input{src/ch03-motivating-example2}
\input{src/ch03-motivating-example3}
\input{src/ch04-methodology1}
\input{src/ch04-methodology2}

\input{src/ch04-methodology3}
\input{src/ch05-evaluation1}

\input{src/ch05-evaluation2}
\input{src/ch05-evaluation3}
\input{src/ch06-discussion}
\input{src/ch07-conclusion}

\bibliographystyle{ACM-Reference-Format}
\bibliography{src/references}

\appendix

\end{document}

%% file: src/ch00-abstract.tex
Downstream kernels maintained by Linux distributions share upstream code, and therefore inherit upstream vulnerabilities. Verifying whether a given upstream vulnerability can be triggered on a specific downstream kernel requires proof-of-concept (PoC) migration, which in the kernel setting involves adapting not only the upstream PoC but also the configuration options it depends on. However, as distributions customize downstream kernels for their own needs, two types of drift arise. \textit{Configuration option drift} disables options required for booting the kernel or initializing kernel resources (\eg network interfaces) referenced by a PoC, preventing the guest from booting or leaving the vulnerable code unreachable. \textit{Code context drift} alters the code surrounding the vulnerability, so that the upstream PoC can no longer establish the triggering conditions. Existing kernel-oriented PoC migration approaches only partially address one type of drift, while general-purpose agents attempt both but are limited by a lack of guidance from prior experience and runtime state, with repeated attempts incurring unnecessary time and token costs.

In this paper, we first conduct a preliminary study on \todo{361} PoC migration pairs from Linux to four distributions (\ie \textsc{Ubuntu}, \textsc{Fedora}, \textsc{SUSE}, and \textsc{Debian}), evaluating existing approaches and analyzing causes of failed migrations. Then, based on the findings, we propose \tool, a multi-agent framework that addresses both types of drift. 
To address configuration option drift, it first builds a global mapping from kernel resources to their dependent configuration options, enables the configuration options required by the PoC before compiling the downstream kernel, and then boots the kernel in a \textsc{QEMU} guest, iteratively diagnosing boot failures and distilling validated repairs into persistent skills reused across migrations. To address code context drift, it compares execution traces from upstream and downstream PoC executions to localize divergences, instruments the relevant code locations to capture the runtime states of critical variables, and uses the observed state differences to guide PoC migration to the downstream kernel. Our evaluation has demonstrated that \tool successfully migrates \todo{327} PoC migration pairs with a success rate of \todo{0.91}, approximately \todo{1.5}$\times$ that of the strongest baseline (\todo{0.62}). Beyond this dataset, \tool has successfully uncovered \todo{42} previously unreported downstream impacts of known upstream vulnerabilities, \todo{and its migrated PoCs improve \textsc{PortGPT}’s patch migration success rate by 46.3\% on average}, confirming its practical usefulness in real-world deployment. 

%% file: src/ch01-introduction.tex
\section{Introduction}
\label{sec:introduction}

The upstream Linux kernel serves primarily as a development and testing target. In practice, real-world systems~typically run a \emph{downstream Linux kernel} (also known as a \emph{distribution kernel}), which a Linux distribution develops by selecting an upstream Linux kernel version and customizing its code and configuration options for its hardware and deployment scenarios~\cite{SyzBridge2024}. Prominent downstream kernels include those maintained by \textsc{Ubuntu}~\cite{Ubuntu}, \textsc{Fedora}~\cite{Fedora}, \textsc{SUSE}~\cite{SUSE},~and \textsc{Debian}~\cite{Debian}.
These widely deployed downstream kernels share upstream code, and therefore inherit upstream vulnerabilities. Such vulnerabilities can lead to privilege escalation, denial of service, and arbitrary code execution, and Linux kernel vulnerabilities of these kinds have been repeatedly exploited in the wild~\cite{CISAKEV}.
Downstream maintainers therefore need to verify which upstream vulnerabilities can be triggered on their downstream kernels in order to prioritize remediation.
A direct approach is to replay an upstream PoC on the downstream kernel.
However, downstream customizations introduce two types of drift between upstream and downstream kernels, which can make the replay fail.

Specifically, \textit{configuration option drift} refers to differences in the configuration options enabled by the upstream and downstream kernels. To expose more kernel functionalities to fuzzing, \textsc{syzbot}~\cite{Syzbot} enables a broad range~of~configuration options in its tested upstream kernels, whereas distributions tailor their configuration options to deployment~needs, disabling some features or building them as modules that are not loaded by default~\cite{Syzkaller2026,SyzBridge2024}. When these configuration options are the ones on which the PoC's triggering path depends, the vulnerable code becomes unreachable.~A~straightforward workaround is to enable all available configuration options. However, it alters the downstream kernel's functionality and execution paths, introducing uncertainty into vulnerability reproduction~\cite{LittleGoes2025}. \textit{Code context drift}~refers to differences in the source code surrounding the vulnerability, such as changes to control flow, data flow, or synchronization logic. These changes alter the conditions required to trigger the vulnerability, so that the PoC can no longer establish them on the downstream kernel.
Indeed, replaying upstream PoCs reproduces only 19.1\% of vulnerabilities on each downstream distribution on average~\cite{SyzBridge2024}.
With over 2,300 Linux-related CVE entries recorded in the first half of 2026 alone~\cite{KroahHartmanCVEStats2026}, manual PoC migration cannot keep pace with this volume, making its automation essential.

\textit{\textbf{Existing Approaches}}. Existing approaches address the two types of drift only partially.
For configuration option drift, \textsc{SyzBridge}~\cite{SyzBridge2024}, the only existing approach dedicated to kernel PoC migration, identifies the configuration options required by the kernel functions under test through function tracing and static analysis rules. However, it overlooks the runtime resources that the PoC prepares for testing, such as network interfaces, so the configuration options behind these resources may remain disabled. It also excludes code context drift from its scope.
For code context drift, directed greybox fuzzing (DGF) approaches such as \textsc{SyzDirect}~\cite{SyzDirect2023} use vulnerability reports, patches, or static analysis to guide syscall sequence generation toward the vulnerable code~\cite{semfuzz2017,SyzDirect2023,ddrace2023}. However, they do not handle configuration option drift, and search from scratch without leveraging the upstream PoC, facing a much larger exploration space.
Recently, large language model (LLM) agents have shown success in feedback-driven tasks such as compilation error repair, software building, and program repair~\cite{RustAssistant2025,CXXCrafter2025,RepairAgent2025}. General-purpose agents such as \textsc{Claude Code}~\cite{ClaudeCode} and~\textsc{Codex}~\cite{Codex} can therefore attempt to address both types of drift by inspecting source code, executing commands, and modifying PoCs. However, they modify PoCs through an incremental ``observation-reasoning-execution'' workflow based on source code differences between upstream and downstream kernels, but struggle to determine whether migration failures stem from configuration option drift or code context drift. This lack of guidance from reusable prior experience leads to repeated exploration and unnecessary time and token costs, while the absence of runtime state evidence can cause root cause misdiagnoses, resulting in ineffective PoC modifications or premature termination of PoC migration based on incorrect conclusions that the vulnerability is no longer triggerable.

\textit{\textbf{Preliminary Study}}. To quantify the impact of these gaps, we conduct a preliminary study (Sec.~\ref{sec:preliminary-study}). We construct \todo{361} PoC migration pairs from \textsc{syzbot} PoCs and four distributions (i.e., \textsc{Ubuntu}, \textsc{Fedora}, \textsc{SUSE}, and \textsc{Debian}), evaluate \textsc{SyzBridge}, \textsc{SyzDirect}, \textsc{Claude Code}, and \textsc{Codex} on these pairs, and attribute each failed migration to the stage at which it is blocked, \ie \emph{QEMU startup} ($S_1$), the PoC's \emph{initialization routine} ($S_2$), or its \emph{syscall sequence execution} ($S_3$).
These approaches reproduce only \todo{0.05} to \todo{0.62} of the pairs.
At $S_1$, \textsc{SyzBridge} and \textsc{SyzDirect} fail to boot many downstream kernels with the QEMU settings that \textsc{syzbot} provides for the upstream kernel, whereas \textsc{Claude Code} and \textsc{Codex} establish usable guests but explore adaptations from scratch for each pair without reusing prior experience.
At $S_2$, failures caused by configuration option drift account for \todo{0.43} of all failures on average, and reach \todo{0.70} for \textsc{SyzDirect}, which does not adapt downstream configuration options.
At $S_3$, failures caused by code context drift dominate for \textsc{SyzBridge}, \textsc{Claude Code}, and \textsc{Codex}, accounting for \todo{0.73}, \todo{0.60}, and \todo{0.63} of their failures, respectively.

\textit{\textbf{Our Approach}}. To address these failures, we propose \tool, a multi-agent framework consisting of three modules.
First, \emph{Configuration Options Adaptation} (Module~1) prioritizes resolving failures in $S_2$ by building a global mapping from kernel resources to their dependent configuration options to enable the configuration options affected by the drift. It then recompiles the downstream kernel, and provides the resulting kernel image as input to $S_1$.
Next, \emph{QEMU Settings Adaptation} (Module~2) addresses downstream kernel boot failures at $S_1$ by iteratively diagnosing failures and adjusting QEMU settings using experience-derived skills from prior adaptations.
Finally, \emph{Iterative Runtime State Driven PoC Migration} (Module~3) addresses failures at $S_3$ by comparing upstream and downstream execution traces to localize divergence points, instrumenting both kernels to collect runtime states, and diagnosing code context drift to repair the PoC.
When a repair requires rebuilding the kernel, the process returns to \emph{Configuration Options Adaptation} (Module~1). It finally outputs the adapted configuration options and QEMU settings, together with a PoC that triggers the vulnerability in the downstream kernel.

\cyh{\textit{\textbf{Evaluation}}. We conduct extensive experiments to evaluate the effectiveness, ablation, usefulness, and cost of \tool. On \todo{361} migration pairs  from \textsc{Ubuntu}, \textsc{Fedora}, \textsc{SUSE}, and \textsc{Debian}, \tool migrates \todo{327} pairs with a success rate of \todo{0.91}, approximately \todo{1.5}$\times$ that of the strongest baseline (\todo{0.62}). Our ablation study shows that each evaluated component contributes to the overall effectiveness. Replacing the backbone LLM with \todo{\textsc{Grok 4.6}} yields a success rate of \todo{0.81} (\todo{291} pairs), showing that \tool remains effective with another backbone model. Beyond the evaluation dataset, \tool successfully uncovers \todo{42} previously unreported downstream impacts of known upstream vulnerabilities on the latest kernels of the four downstream distributions. \todo{Furthermore, the PoCs migrated by \textsc{DriftKaller} improve \textsc{PortGPT}’s~\cite{PortGPT2026},  a state-of-the-art LLM-based approach to automated patch backporting, success rate by 46.3\% on average.} Moreover, \tool consumes \todo{7.74M} tokens per migration task on average, \todo{38\%} fewer than \textsc{Codex} and \todo{47\%} fewer than \textsc{Claude Code}.}

\textit{\textbf{Contributions}}. In summary, this work makes the following main contributions.
\begin{itemize}[leftmargin=1.2em, topsep=3pt, itemsep=2pt, parsep=0pt]
  \item \cyh{\textit{Preliminary Study.} We evaluate existing PoC migration approaches on \todo{361} PoC migration pairs, classify failed migrations by stage ($S_1$--$S_3$), and analyze their root causes.}
  \item \cyh{\textit{Novel Approach.} We propose \tool, a multi-agent framework that combines configuration options adaptation, QEMU settings adaptation, and iterative runtime state driven PoC migration to address failures across $S_1$--$S_3$.}
  \item \cyh{\textit{Comprehensive Evaluation.} \tool successfully migrates \todo{327} of \todo{361} PoC migration pairs  at a \todo{0.91} success rate, approximately \todo{1.5}$\times$ that of the strongest baseline. It also successfully uncovers and confirms \todo{42} previously unreported downstream impacts of known upstream vulnerabilities, \todo{and improves \textsc{PortGPT}’s patch migration success rate by 46.3\% on average through its migrated PoCs.}}
\end{itemize}

%% file: src/ch02-related-work.tex
\section{Related Work}
\label{sec:related-work}

\subsection{Configuration Option Migration}
Configuration option drift renders some kernel functionality required by an upstream PoC unavailable in the downstream kernel, preventing the PoC from executing as intended. An intuitive solution is to enable a broad range of configuration options to restore the missing functionality. However, indiscriminately enabling unrelated configuration options can alter the downstream kernel's available functionality and consequently the execution paths taken by the same PoC~\cite{LittleGoes2025}, introducing additional uncertainty into downstream vulnerability reproduction. Therefore, configuration option migration approach should use the downstream kernel’s original configuration as a baseline to identify and enable the configuration options required by the PoC, while minimizing configuration changes unrelated to the migration task.
As the only existing approach to kernel PoC migration, \textsc{SyzBridge}~\cite{SyzBridge2024} uses ftrace~\cite{KernelFtrace}, a kernel function tracing tool, together with predefined static analysis rules to identify the configuration options required to enable the kernel functionalities under test. However, it overlooks the kernel runtime resources that PoCs specifically prepare for testing. For example, testing network-related modules requires the relevant network interfaces to be created and configured in advance. Missing resources therefore cause migration to fail. Furthermore, this configuration option migration approach excludes the effects of code context drift from its scope. Even when the required resources are available, changes in kernel control flow  still prevent vulnerability reproduction on downstream kernels.

\subsection{Code Context Adaptation}
\label{sec:related-directed-fuzzing}
Code context drift may alter kernel execution paths and invalidate an upstream PoC's original triggering condition on a downstream kernel. Restoring vulnerability reproduction requires adapting the existing PoC to account for code context drift in the downstream kernel or generating new inputs that satisfy the downstream triggering condition. To the best of our knowledge, no adaptation-based approach has been proposed for this problem; directed greybox fuzzing (DGF) is a representative technique for achieving the latter goal, guiding input generation and mutation to steer execution toward target code locations.
Existing DGF approaches~\cite{semfuzz2017,SyzDirect2023,ddrace2023} use vulnerability reports, patches, or static analysis results to identify target-related syscalls, dependencies, and parameter constraints, thereby guiding PoC generation. However, these approaches do not account for the impact of configuration option drift on PoC execution. Moreover,~they primarily guide input generation toward target code locations without leveraging the vulnerability-triggering condition already established by the upstream PoC. Consequently, directly applying them to downstream vulnerability reproduction often requires re-exploring conditions already satisfied by the upstream PoC, introducing unnecessary search overhead.


\subsection{User-Space Migration Approaches}
\label{sec:related-user-space-works}
Existing user-space migration approaches determine whether a known vulnerability affects other versions or software, either statically by locating the vulnerable code or dynamically by executing a PoC that triggers the vulnerability. On the static side, recurring vulnerability detection approaches, such as \textsc{MVP}~\cite{MVP2020} and \textsc{MOVERY}~\cite{MOVERY2022}, match vulnerability and patch signatures to locate potentially recurring vulnerable code in target programs. They determine whether~vulnerable code is present, but provide no executable evidence that the vulnerability remains triggerable in the target programs.

Dynamic approaches provide such evidence by adapting an existing PoC to the target. For trace-guided approaches, such as \textsc{VulScope}~\cite{VulScope} and \textsc{TransferFuzz}~\cite{TransferFuzz}, use reference execution traces to guide input mutation in target programs. For client-oriented approaches, including \textsc{TRANSFER}~\cite{transfer2022}, \textsc{VESTA}~\cite{VESTA}, and \textsc{ChainFuzz}~\cite{chainfuzz2025}, reconstruct library-level triggering conditions through client applications. For LLM-assisted migration, \textsc{Diffploit}~\cite{Diffploit} combines code differences and execution feedback to iteratively adapt exploits. For user-space DGF, they steer input generation toward target locations using distance-based scheduling~\cite{AFLGo,hawkeye2018}, reachability conditions and data dependencies~\cite{beacon2022,windranger2022,dafl2023}, or target execution states and LLM-derived guidance~\cite{cafl2021,sdfuzz2024,magneto_2024,locus_2026}. 
However, these user-space approaches cannot be directly applied to kernel PoC migration, as their input models and mutation operators are not designed to handle syscall sequences and resource dependencies in kernel PoCs. Moreover, they do not jointly address configuration option drift and kernel-specific code context drift, which can prevent vulnerability reproduction on downstream kernels.



%% file: src/ch03-preliminary.tex

\section{Preliminary Study}
\label{sec:preliminary-study}

To evaluate the effectiveness of existing approaches and identify the problems in kernel PoC migration, we conduct a preliminary study. First, we construct a benchmark comprising PoC migration pairs from Linux to four distributions~(\ie \textsc{Ubuntu}, \textsc{Fedora}, \textsc{SUSE}, and \textsc{Debian}). Second, we run existing approaches on this benchmark, and count the pairs for which migration succeeds or fails. Finally, we analyze logs of failed cases to summarize the stages at which migration is blocked and the underlying causes.

\subsection{Study Design}
\label{sec:study-design}
\subsubsection{Baseline Selection.}
\label{sec:baseline-selection}
To select baselines, we conducted a literature review using \emph{PoC migration} and \emph{directed greybox fuzzing} (DGF) as search keywords, followed by snowballing over the related work of the retrieved papers. We excluded approaches that operate on user-space programs, \eg \textsc{TransferFuzz}~\cite{TransferFuzz} and \textsc{AFLGo}~\cite{AFLGo}, since they assume a program-level harness and cannot drive the syscall interface and virtual machine execution required for kernel PoC migration. 
This left two kernel-oriented approaches, \ie \textsc{SyzBridge}~\cite{SyzBridge2024} and \textsc{SyzDirect}~\cite{SyzDirect2023}. 
\textsc{Diffploit}~\cite{Diffploit} has shown that LLMs can effectively migrate PoCs across versions of Java libraries, but it targets user-space programs. We therefore adopt two general-purpose agents, \ie \textsc{Claude Code}~\cite{ClaudeCode} and \textsc{Codex}~\cite{Codex}, to examine whether this capability extends to kernel PoC migration. Both agents inspect kernel source code, interact with the QEMU guest through commands, and revise their actions based on execution feedback. 
We run the two kernel-oriented approaches with their default configuration from their original publications, and both agents with their default configuration, without any custom scaffolding, on the same base model, \ie \todo{\textsc{DeepSeek V4 Flash}}~\cite{DeepSeek}, so that observed differences reflect the agent rather than the model. Both approach and agents are given the same time budget of 1.5 hours per migration task, matching the budget used by \textsc{SEC-bench Pro}~\cite{SECBenchPro2026} for kernel PoC generation, a conservative setting since migration starts from an existing upstream PoC rather than a vulnerability description. All baselines receive the same inputs; and both agents are driven by the same prompt, which provides the upstream PoC and asks the agent to migrate it to the downstream kernel. The full prompt is available in our artifact~\cite{DriftKallerArtifact}.



\subsubsection{Benchmark Construction.}
\label{sec:groundtruth-construction}
Since the dataset used by \textsc{SyzBridge}~\cite{SyzBridge2024} is not publicly available, we construct our own ground truth in three steps as follows.
\begin{enumerate}[label=(\arabic*), leftmargin=1.8em, topsep=3pt, itemsep=2pt, parsep=0pt]
  \item \textit{Collecting Upstream Kernel Vulnerabilities.} Following \textsc{SyzBridge}~\cite{SyzBridge2024}, we focus on memory-related kernel vulnerabilities due to their potential for severe security consequences (\eg  privilege escalation). Specifically, we collect vulnerabilities reported by \textsc{syzbot}~\cite{Syzbot} on upstream Linux kernels between January 2023 and June 2026, retaining only those detected by \textsc{KASAN}~\cite{KernelKASAN} and accompanied by both a PoC and a corresponding fix patch. This yields \todo{365} vulnerabilities and their corresponding PoCs and fix patches.

  \item \textit{Validating Upstream Reproducibility.} We manually replay each PoC \todo{five} times on the corresponding upstream kernel using the environment provided by \textsc{syzbot} (\ie the kernel configuration options and \textsc{QEMU} settings).~We~retain only PoCs that reproduce the vulnerability in all \todo{five} runs, since a PoC that cannot reliably reproduce the vulnerability on the upstream kernel cannot serve as a valid starting point for migration. This step leaves \todo{130} vulnerabilities.

  \item \textit{Locating Downstream Fix Patches.} For each remaining vulnerability, we locate its fix patch in every downstream kernel, \ie \textsc{Ubuntu}, \textsc{Fedora}, \textsc{SUSE}, and \textsc{Debian}. 
  A located fix patch shows that the distribution considered its kernel affected. We therefore take the version preceding the patch as the downstream kernel, where the vulnerability still exists and can in principle be triggered. 
  To locate these patches at scale, we follow Tan et al.~\cite{Tan2022PatchManagement}, and adopt a semi-automated method. Taking the upstream fix commit as the reference, we scan the commits of each downstream kernel, and match them against the reference by commit message and code diff. Matches supported by strong evidence, such as an identical code diff, are accepted automatically.
  The remaining candidates, matched only by weaker signals such as a shared commit title, are verified manually by the authors. 
  In total, we locate fix patches for \todo{94}, \todo{103}, \todo{88}, and \todo{76} migration pairs in \textsc{Ubuntu}, \textsc{Fedora}, \textsc{SUSE}, and \textsc{Debian}, respectively, yielding \todo{361} PoC migration pairs in total.
  Formally, we denote each upstream vulnerability $v$ and its downstream kernel $k$ in one distribution as a PoC migration pair $(v, k)$. 
\end{enumerate}

\subsubsection{Execution Protocol.}
\label{sec:execution-protocol}
We run each baseline against every PoC migration pair in our benchmark, and collect the execution logs. In the initial runs, \textsc{SyzBridge} and \textsc{SyzDirect} fail during QEMU startup in many cases. By analyzing the logs, we find that configuration options differ substantially between upstream and downstream kernels~(\ie~configuration options drift). These differences prevent the QEMU startup parameters provided by \textsc{syzbot} for upstream kernels from being used unchanged with the target downstream kernels. In contrast, \textsc{Claude Code} and \textsc{Codex} can automatically adjust the QEMU startup parameters in response to startup errors, and establish working test environments. To further evaluate the migration capabilities of \textsc{SyzBridge} and \textsc{SyzDirect} once the test environment is ready, we use the QEMU parameters adapted by these agents as the initial settings for both approaches, and rerun the migration experiments.

\subsubsection{Evaluation Metrics and Analysis Procedure.}
\label{sec:evaluation-metrics}
We adopt the \textit{success rate (SR)} to evaluate the effectiveness of each baseline. A pair $(v, k)$ is counted as successfully migrated when a baseline produces a PoC that triggers $v$ on kernel $k$. Following the crash-based vulnerability verification practice in prior studies~\cite{SyzBridge2024,transfer2022}, we determine whether the vulnerability is reproduced by matching the crash type and crashing function in the downstream crash report against those in the upstream report of $v$.
SR is the fraction of migrated pairs among all evaluated pairs. A pair left non-migrated within budget is counted as a failure. For failed cases, we examine each baseline's execution logs to summarize the necessary conditions that remain unmet at the end of each run. We group cases with similar unmet conditions~to~identify the stages at which migration is blocked. We observe that migration can be blocked at three main stages, QEMU startup, the PoC’s initialization routine, and the PoC’s syscall sequence execution. The classification criteria are as follows.
\begin{enumerate}[label=(\arabic*), leftmargin=1.8em, topsep=3pt, itemsep=2pt, parsep=0pt]
\item QEMU Startup ($S_1$). A guest environment ready for testing cannot be established, e.g., because the kernel crashes~during guest startup, the root filesystem cannot be mounted, or the SSH connection required for testing is unavailable.

\item PoC’s Initialization Routine ($S_2$). The guest environment is available, but the resources required by the syscall sequence have not been successfully initialized. For example, network interfaces are not successfully created or configured, causing subsequent syscalls that reference them to fail early because the resources are unavailable.

\item PoC’s Syscall Sequence Execution ($S_3$). The guest environment and required resources are ready, but executing the syscall sequence does not reproduce the vulnerability within the allotted budget.
\end{enumerate}



\subsection{Failure Analysis}
\label{sec:preliminary-study-failure-analysis}
\begin{table}[!t]
  \centering
  \caption{Migration success and failure attribution of existing baselines across downstream distributions.
  \emph{\#Pairs} denotes the number of evaluated pairs in each distribution.
  For each baseline, \emph{SR} is the fraction of evaluated pairs that are successfully migrated.
  $S_1$, $S_2$, and $S_3$ are the fractions of that baseline's non-migrated pairs whose failures are attributed to stages $S_1$, $S_2$, and $S_3$, respectively (\textsc{SyzBridge} and \textsc{SyzDirect} run with the adapted QEMU settings in Sec.~\ref{sec:execution-protocol}).
  \emph{Overall} is computed from counts pooled across all distributions.
  Bold marks the highest \emph{SR} in each row and the largest failure fraction for each baseline.}
  \label{tab:preliminary-results}
  \small
  \setlength{\tabcolsep}{2pt}
  \begin{tabular*}{\linewidth}{@{\extracolsep{\fill}}lr cccc cccc cccc cccc@{}}
    \toprule
    & & \multicolumn{4}{c}{\textsc{SyzBridge}} & \multicolumn{4}{c}{\textsc{SyzDirect}} & \multicolumn{4}{c}{\textsc{Claude Code}} & \multicolumn{4}{c}{\textsc{Codex}} \\
    \cmidrule(lr){3-6}\cmidrule(lr){7-10}\cmidrule(lr){11-14}\cmidrule(lr){15-18}
    \textbf{Distro} & \textbf{\#Pairs} & SR & $S_1$ & $S_2$ & $S_3$ & SR & $S_1$ & $S_2$ & $S_3$ & SR & $S_1$ & $S_2$ & $S_3$ & SR & $S_1$ & $S_2$ & $S_3$ \\
    \midrule
    \textsc{Ubuntu} & 94  & 0.33 & 0.00 & 0.17 & \textbf{0.83} & 0.07 & 0.00 & \textbf{0.66} & 0.34 & \textbf{0.69} & 0.00 & \textbf{0.52} & 0.48 & 0.64 & 0.00 & 0.41 & \textbf{0.59} \\
    \textsc{Fedora} & 103 & 0.05 & 0.00 & 0.23 & \textbf{0.77} & 0.08 & 0.00 & \textbf{0.62} & 0.38 & 0.67 & 0.00 & 0.18 & \textbf{0.82} & \textbf{0.68} & 0.00 & 0.18 & \textbf{0.82} \\
    \textsc{SUSE} & 88  & 0.07 & 0.00 & 0.24 & \textbf{0.76} & 0.03 & 0.00 & \textbf{0.67} & 0.33 & \textbf{0.44} & 0.00 & 0.29 & \textbf{0.71} & 0.39 & 0.00 & 0.30 & \textbf{0.70} \\
    \textsc{Debian} & 76  & 0.09 & 0.00 & 0.42 & \textbf{0.58} & 0.01 & 0.00 & \textbf{0.87} & 0.13 & 0.66 & 0.00 & \textbf{0.77} & 0.23 & \textbf{0.70} & 0.00 & \textbf{0.74} & 0.26 \\
    \midrule
    \textbf{Overall} & 361 & 0.14 & 0.00 & 0.27 & \textbf{0.73} & 0.05 & 0.00 & \textbf{0.70} & 0.30 & \textbf{0.62} & 0.00 & 0.40 & \textbf{0.60} & 0.60 & 0.00 & 0.37 & \textbf{0.63} \\
    \bottomrule
  \end{tabular*}
\end{table}


\subsubsection{Overall Effectiveness Results.} 

 As shown in Table~\ref{tab:preliminary-results}, existing baselines achieve overall success rates ranging~from \todo{0.05} to \todo{0.62}, indicating that migrating upstream PoCs to downstream kernels remains challenging. \textsc{Claude Code}~achieves the highest overall success rate of \todo{0.62}, but its performance varies substantially across distributions, \ie \todo{0.44} on \textsc{SUSE} and \todo{0.69} on \textsc{Ubuntu}. Even the best-performing baseline fails to migrate PoCs for a substantial proportion of pairs.

\subsubsection{Stage-Wise Results.} 

The stage-wise results further reveal where migration is blocked. Under their default settings, \textsc{SyzDirect} fails at $S_1$ for all evaluated pairs (\todo{100\%}), while \textsc{SyzBridge} has an average $S_1$ failure rate of \todo{91.2\%} across~the four distributions. In contrast, general-purpose agents establish usable test environments by adapting QEMU settings. We therefore rerun \textsc{SyzBridge} and \textsc{SyzDirect} using these adapted settings, leaving no remaining failures at $S_1$, as shown in Table~\ref{tab:preliminary-results}. Once the test environment is ready, $S_2$ and $S_3$ become the main obstacles.
The proportion of failures attributed to $S_2$ averages 0.43 across the four baselines. \textsc{SyzDirect} does not adapt to the downstream kernel configuration options, so most of its failures (0.70) are attributed to $S_2$. For \textsc{SyzBridge}, \textsc{Claude Code}, and \textsc{Codex}, failures are concentrated at $S_3$, accounting for 0.73, 0.60, and 0.63 of their respective failures. We further examine three representative cases to analyze the root causes of failures at $S_1$ (Sec. ~\ref{sec:motivation-qemu-startup}), $S_2$ (Sec. ~\ref{sec:motivation-config-option-drift}) and $S_3$ (Sec. ~\ref{sec:motivation-code-context-drift}), and explain why existing baselines cannot resolve these problems.

%% file: src/ch03-motivating-example1.tex
\subsubsection{Case Study 1: QEMU Starup Failure}
\label{sec:motivation-qemu-startup}

We use CVE-2025-38377~\cite{CVE202538377NVD} to show how QEMU settings provided by \textsc{Syzbot} for reproducing a vulnerability in the upstream kernel can prevent the creation of a virtual test environment when reused for a downstream kernel, thereby requiring adaptation effort for existing kernel PoC migration approaches~\cite{SyzBridge2024,SyzDirect2023}.

\begin{figure}[!t]
  \centering
  \begin{minipage}[t]{0.42\linewidth}
    \centering
    \vspace{0pt}
    \includegraphics[width=\linewidth]{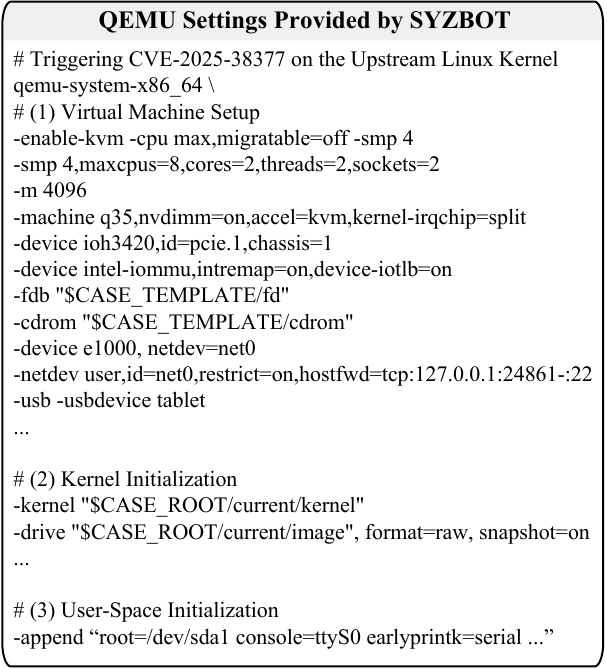}\\[1pt]
    {\footnotesize\centering (a)~QEMU settings block the creation of a virtual test environment for the downstream kernel.\par}
  \end{minipage}\hfill
  \begin{minipage}[t]{0.56\linewidth}
    \centering
    \vspace{0pt}
    \includegraphics[width=\linewidth]{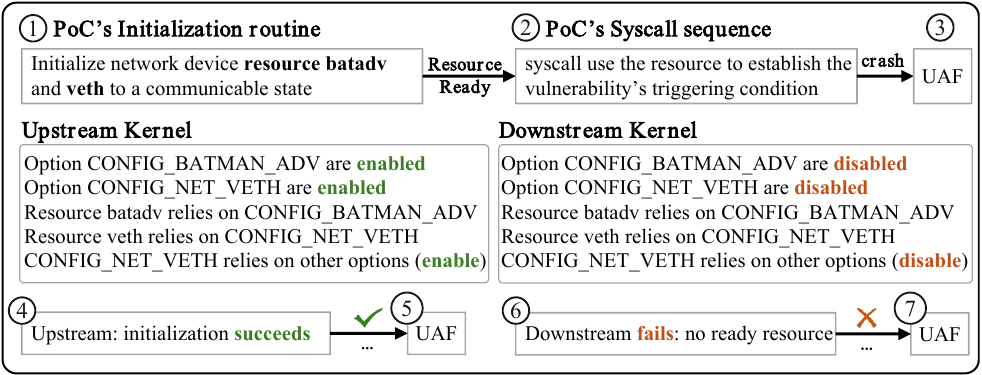}\\[1pt]
    {\footnotesize\centering (b)~Configuration option drift causes an early failure.\par}
    \vspace{4pt}
    \includegraphics[width=\linewidth]{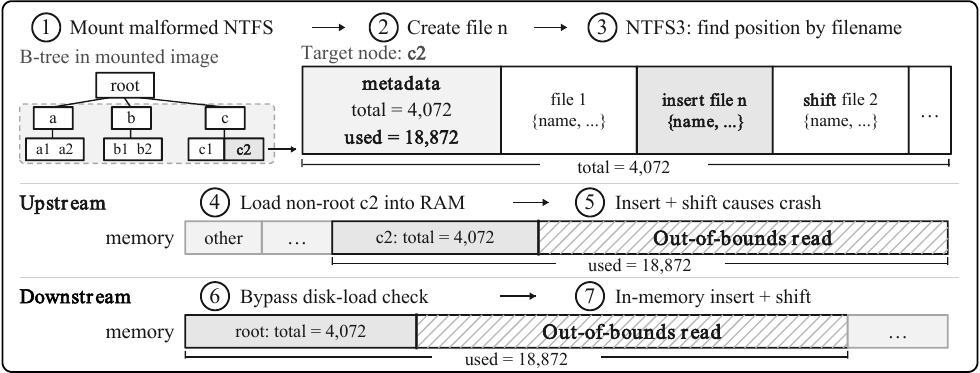}\\[1pt]
    {\footnotesize\centering (c)~Code context drift makes the original path unreachable.\par}
  \end{minipage}
  \caption{Illustrative examples of QEMU settings (a), configuration option drift (b), and code context drift (c).}
  \Description{Three panels. The left panel is the QEMU setting provided by syzbot. The upper right panel shows configuration option drift: upstream enables the options that batadv and veth depend on, and downstream disables them. The lower right panel shows code context drift: a downstream check blocks the original non-root triggering path.}
  \label{fig:motivating-env-drift}
\end{figure}

\textbf{How QEMU establishes a virtual test environment.} Fig.~\ref{fig:motivating-env-drift}~(a) shows the QEMU settings. We organize these settings into three groups according to the stages through which a guest (\ie virtual test environment) progresses from creation to ready, \ie \textit{Virtual Machine Setup}, \textit{Kernel Initialization}, and \textit{User-Space Initialization}.
In the first stage, QEMU creates the virtual machine by configuring its hardware. For example, \code{-machine q35} selects a virtual motherboard based on the Intel Q35 chipset, \code{-m 4096} allocates 4096 MB of memory, \code{-cpu} specifies a CPU, and \code{-device e1000}~enables a virtual E1000 network device.  
In the second stage, QEMU boots the kernel on the configured virtual hardware.~The \code{-kernel} and \code{-drive} options specify the kernel image under test and the disk image containing the user-space environment, respectively.
In the third stage, QEMU uses \code{-append} to pass command-line arguments to the kernel in the guest, guiding root file system mounting and user-space initialization. For example, \code{root=/dev/sda1} specifies that the file system on the first partition of the disk image should be mounted as the root file system. Once the root file system is mounted, the default initialization program is executed to start SSH sevice. Finally, the testing tool on the host verifies SSH connectivity, and uploads the testing engine to the guest, making the environment ready for testing.

\textbf{How QEMU settings block downstream test environment creation.} Reusing these QEMU settings for the downstream kernels of all four distributions fails to establish usable test environments, leading to failures in the second and third stage. The failure in the second stage arises because the downstream kernel lacks the driver required to access the disk. Specifically, the kernel accesses the disk through a disk controller provided by the motherboard. In the settings shown in Fig.~\ref{fig:motivating-env-drift}~(a), the \code{q35} motherboard emulated by QEMU provides an \code{AHCI} controller. However, \code{CONFIG\_SATA\_AHCI}, which enables the driver for this controller, is typically disabled in downstream kernels. Consequently, the kernel~cannot access the disk, causing the startup of the gust to fail prematurely.
Even when the disk access succeeds, another failure in the third stage can still prevent the guest from becoming ready. Specifically, upon entering this stage, the initialization program on the disk starts the prerequisite user-space services according to service dependencies before it can start SSH. In this example, one such service is \code{binfmt}, which specifies the tools used to execute particular types of programs~\cite{KernelBinfmtMisc}. We find that this service fails to start because it depends on \code{CONFIG\_BINFMT\_MISC}, which is also disabled in downstream kernels. As a result, this failure blocks the startup of subsequent services in the initialization sequence, leaving SSH unavailable and causing the startup of the guest to fail.

\textbf{Why existing baselines cannot bypass this block.} \textsc{SyzBridge}~\cite{SyzBridge2024} focuses only on $S_3$. It uses ftrace~\cite{KernelFtrace} to selectively collect function traces from upstream and downstream kernels during the execution of a PoC's syscall sequence, and identifies the relevant configuration options by mapping functions missing from the downstream traces to their dependencies. However, directly extending this mechanism to $S_1$ is challenging. First, unlike $S_3$, where function tracing is confined to the PoC's syscall sequence, $S_1$ involves a much broader range of kernel initialization activities, requiring the identification of failure-related function differences from extensive boot-time traces. Second, these differences do not necessarily indicate disabled configuration options, as they may also arise from differences in initialization behavior between upstream and downstream kernels. Therefore, even with boot-time traces available, identifying the kernel functionality responsible for startup failures and tracing it back to the relevant configuration options requires correlating function-level differences with QEMU settings and startup logs. Extending \textsc{SyzBridge}'s existing mechanism to $S_1$ thus incurs additional trace analysis and cross-layer dependency diagnosis overhead.
\textsc{SyzDirect}~\cite{SyzDirect2023} can reproduce target vulnerabilities in downstream kernels through directed syscall sequence generation, but this process requires a working QEMU test environment for the downstream kernel. Since \textsc{SyzDirect} does not support QEMU settings adaptation, its directed testing cannot proceed when the test environment fails to become ready at $S_1$, preventing it from overcoming this obstacle independently.
General-purpose agents such as \textsc{Claude Code}~\cite{ClaudeCode} and \textsc{Codex}~\cite{Codex} can use failure feedback to adjust QEMU settings and repeatedly recompile the kernel to accommodate these settings. However, startup failures do not directly reveal their underlying causes. For example, a ``VFS root filesystem mount'' failure may result from a missing disk driver or an incorrect root device path, requiring agents to investigate multiple possible causes and retry different fixes. These repeated attempts and kernel recompilations incur substantial time overhead. In this case, $S_1$ alone takes \todo{58} minutes, consuming \todo{64\%} of the \todo{1.5}-hour migration budget.

%% file: src/ch03-motivating-example2.tex
\subsubsection{Case Study 2: Configuration Option Drift}
\label{sec:motivation-config-option-drift}

We use CVE-2025-38377~\cite{CVE202538377NVD} to illustrate how configuration option drift blocks PoC execution and causes early failure during PoC migration. 
As shown in Fig.~\ref{fig:motivating-env-drift}~(b), the PoC first runs its initialization routine to initialize the network device resource \code{batadv} and \code{veth} to a communicable state (step~\circled{1}). After successful initialization, the PoC's syscall sequence references these resources to establish the vulnerability's triggering conditions (step~\circled{2}), ultimately causing a use-after-free vulnerability (step~\circled{3}).

\textbf{How configuration option drift blocks PoC execution.} Successfully initializing these resources requires the configuration options they depend on and the prerequisite configuration options of those configuration options to be enabled. The upstream kernel enables these configuration options, \ie \code{CONFIG\_BATMAN\_ADV} and \code{CONFIG\_NET\_VETH}, together with the prerequisite configuration options of \code{CONFIG\_NET\_VETH}, so PoC execution reaches the use-after-free vulnerability (steps~\circled{4}--\circled{5}). However, the downstream kernels disable these configuration options. This configuration option drift causes initialization of \code{batadv} and \code{veth} to fail, and blocks PoC execution (steps~\circled{6}--\circled{7}).

\textbf{Why existing baselines cannot migrate this PoC.} Existing baselines overlook or only partially address configuration option drift. \textsc{SyzDirect}~\cite{SyzDirect2023} improves target code reachability through directed generation and mutation of syscall sequences, but does not specifically address configuration option drift during cross-kernel migration. \textsc{SyzBridge}~\cite{SyzBridge2024} only prunes redundant initialization routines without analyzing the configuration options depended on by the retained routines. 
General-purpose agents fail to distinguish between similar failure symptoms caused by configuration option drift and code context drift. Specifically, disabled configuration options in the downstream kernel prevent the upstream PoC from initializing \code{batadv} and \code{veth}, leaving the vulnerability-triggering path unreachable. However, the agents incorrectly attribute the failed PoC execution to the vulnerability-triggering conditions no longer holding~in~the~downstream kernel. With much of the budget already consumed at $S_1$, limited opportunities for further interaction and validation prevent the agents from adequately verifying this diagnosis. Consequently, they treat the unverified assumption that vulnerability migration is structurally impossible as a definitive conclusion and terminate the migration.


%% file: src/ch03-motivating-example3.tex

\subsubsection{Case Study 3: Code Context Drift}
\label{sec:motivation-code-context-drift}

We use CVE-2023-54063~\cite{CVE202354063NVD}, a out-of-bounds read vulnerability in the Linux kernel's NTFS3 driver, to illustrate how code context drift blocks the original triggering path in the downstream kernel.


\textbf{How the vulnerability is triggered in the upstream kernel.} As shown in Fig.~\ref{fig:motivating-env-drift}(c), the PoC first mounts~a~malformed NTFS3 filesystem image (step~\circled{1}). In this image, directory index nodes are organized as a tree. Each node~contains metadata and file objects; file objects record filenames and the corresponding file attributes, while the metadata fields \texttt{total} and \texttt{used} specify the node’s allocated and used space, respectively. The malformed image contains nodes with inconsistent metadata. For example, node $c_2$ has \texttt{used} set to 18,872 bytes, exceeding the 4,072 bytes specified by \texttt{total}. Triggering the vulnerability therefore requires a syscall to create a file $n$ (step~\circled{2}) whose name causes the NTFS3 driver’s traversal logic to select the malformed node $c_2$ as the insertion target based on filename comparisons (step~\circled{3}). The driver then loads this non-root node into memory (step~\circled{4}). During insertion, the entry after the insertion point (\texttt{file 2} in Fig.~\ref{fig:motivating-env-drift}(c)) uses the unchecked \texttt{used} value to calculate the number of bytes to move. The abnormal \texttt{used} bytes ultimately result in an out-of-bounds read vulnerability (step~\circled{5}).


\textbf{How code context drift blocks vulnerability triggering.} \todo{However, the \textsc{Ubuntu} kernel} introduces an additional bounds check in the non-root node loading path (Fig.~\ref{fig:motivating-env-drift}~(c)). This check rejects the malformed node before it reaches the function that causes the out-of-bounds read, preventing the original PoC from triggering the vulnerability. However, the check only guards non-root nodes, and does not eliminate the underlying flaw. We observe that insertion and shifting on the root node are handled separately in another code path that does not perform this check. Therefore, constructing an NTFS3 image with malformed data in a root node bypasses this check (step~\circled{6}), and triggers the vulnerability through the root node loading path (step~\circled{7}).


\textbf{Why existing baselines cannot migrate this PoC.} \textsc{SyzBridge~\cite{SyzBridge2024}} replays the PoC on the downstream kernel without considering code context drift, whereas \textsc{SyzDirect~\cite{SyzDirect2023}} focuses on target code reachability through static~analysis and direct fuzzing without considering vulnerability triggerability. 
Similarly, we observe that general-purpose agents are often constrained by prior knowledge of the upstream triggering path and focus on reaching the crash site, which does not reveal the underlying cause of the failed vulnerability reproduction. As a result, they continue attempting to align the PoC with the upstream triggering path. Specifically, they repeatedly construct malformed non-root nodes in an attempt to bypass the newly introduced check. After ten unsuccessful attempts, they conclude that the vulnerability’s triggering conditions no longer hold, failing to migrate this PoC.

%% file: src/ch04-methodology1.tex
\begin{figure}[t]
  \centering
  \includegraphics[width=\linewidth]{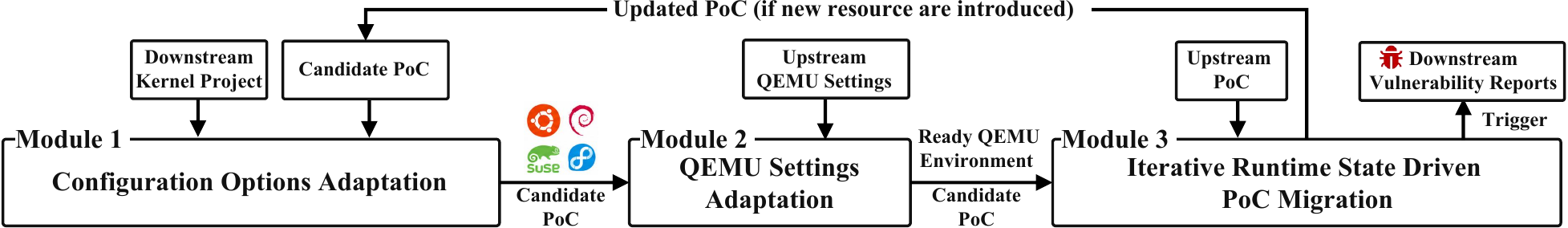}
  \caption{Overview of our approach.}
  \Description{Overview of our approach.}
  \label{fig:method-pipeline}
\end{figure}

\section{Methodology}
\label{sec:method}

\subsection{Overview}
\label{sec:method-overview}

To address the failures observed at stages $S_1$--$S_3$ in Sec.~\ref{sec:preliminary-study-failure-analysis}, we propose \textsc{DriftKaller}. Fig.~\ref{fig:method-pipeline} presents its overall workflow, comprising three modules, \ie \emph{Configuration Options Adaptation} (Module 1), \emph{QEMU Settings Adaptation} (Module 2), and \emph{Iterative Runtime State Driven PoC Migration} (Module 3). Although configuration option drift causes failures in the PoC's initialization routine at $S_2$, the configuration options on which the routine depends can be inferred before QEMU startup by analyzing the routine and kernel source code, without running the kernel. Accordingly, \textsc{DriftKaller} first uses Module 1 to address configuration option drift and compile the downstream kernel under test. Module 2 then establishes a QEMU virtual test environment for this kernel, and Module 3 diagnoses and modifies the PoC based on runtime feedback. Once Module 3 introduces additional configuration option dependencies, the workflow returns to Module 1 to enable the necessary options and recompile the kernel. It then boots the updated kernel using the previously validated QEMU settings, and resumes iterative PoC migration.

\begin{itemize}[leftmargin=1.2em, topsep=3pt, itemsep=2pt, parsep=0pt]
  \item \textbf{Configuration Options Adaptation} (Sec.~\ref{sec:dependency-reasoning}). This module first analyzes the initialization routines template provided by \textsc{Syzkaller}~\cite{Syzkaller2026} and the downstream kernel project to build a \emph{global resource-config mapping} that~links each resource to its dependent configuration options. This mapping is computed once for the downstream kernel project, and reused across all subsequent migration tasks. Initially, the candidate PoC is the original upstream PoC, which is subsequently updated by Module 3 during migration. For each candidate PoC, Module 1 uses the syscall argument semantics provided by \textsc{Syzlang}~\cite{Syzlang2025} to identify the resources referenced by its syscalls, and looks up the mapping to derive the required configuration options. Finally, it enables these configuration options~in~the~downstream kernel, and compiles a kernel image so that PoC's initialization routine can create resources.
  
  \item \textbf{QEMU Settings Adaptation} (Sec.~\ref{sec:skill-generalization}). This module boots a QEMU guest from the compiled kernel image, candidate PoC, and upstream QEMU settings. If the boot fails, it iteratively diagnoses the failure and adjusts QEMU settings, drawing on persistent skills distilled from prior adaptations to narrow the search and avoid repeated exploration.

  \item \textbf{Iterative Runtime State Driven PoC Migration} (Sec.~\ref{sec:poc-migration}). This module replays the original upstream PoC on the upstream kernel and the current candidate PoC on the downstream kernel, comparing their execution traces to localize divergence points. It then instruments both kernels at these points to collect runtime states and diagnose the root cause. Based on the diagnosis, it modifies the current candidate PoC, and validates the changes by replaying it on the downstream kernel, iterating until the vulnerability is triggered in the downstream kernel.
\end{itemize}

\subsection{Configuration Options Adaptation}
\label{sec:dependency-reasoning}

\begin{figure}[!t]
  \centering
  \includegraphics[width=\linewidth]{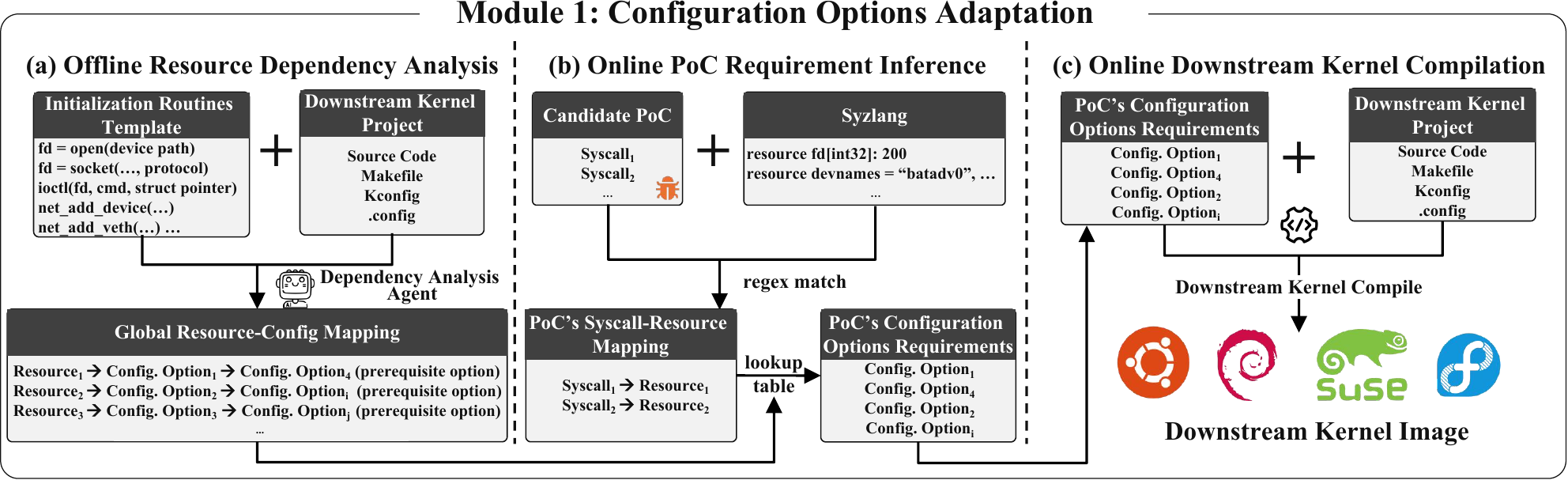}
  \caption{Three steps of module~1: configuration options adaptation.}
  \Description{Three steps of Configuration Options Adaptation. Panel (a) builds a Global Resource-Config Mapping from initialization routine templates and the downstream kernel project. Panel (b) matches PoC syscalls to resources and looks up the required configuration options. Panel (c) enables those options and compiles the downstream kernel.}
  \label{fig:method-module-1}
\end{figure}

Executing the syscall sequence in a PoC requires the resources it references, such as namespace, network interfaces, file descriptors, and device handles.
The availability of these resources depends on whether the corresponding kernel configuration options are enabled. However, due to configuration option drift, the corresponding configuration options in the downstream kernel may be disabled, causing the resources referenced by the syscalls to fail to initialize, leaving the vulnerability triggering path unreachable.
A straightforward idea is to analyze which resources each syscall~references, trace those resources back to configuration options they require, and then enable these configuration options on the downstream kernel. However, naively applying this idea is inefficient; \ie each new PoC requires re-tracing the resource to configuration option dependencies, resulting in significant redundant effort. To avoid such repeated analysis, we propose the configuration options adaptation module that precomputes these dependencies once and reuses them across PoCs.
This module consists of three steps (Fig.~\ref{fig:method-module-1}). \textbf{(a) Offline Resource Dependency Analysis} analyzes the initialization routines template~\cite{SyzkallerLinuxExecutor2026} and the downstream kernel project to build a \emph{global resource-config mapping} that links each resource to its dependent configuration options (\eg $\mathrm{Resource}_1$ depends on $\text{Configuration Option}_1$, which in turn requires $\text{Configuration Option}_4$). This step is performed only once globally for the downstream kernel project, and the resulting mapping is reused across all subsequent migration tasks. \textbf{(b) Online PoC Requirement Inference} uses the syscall argument semantics provided by \textsc{Syzlang}~\cite{Syzlang2025} to identify the resources referenced by the candidate PoC's syscalls, and looks up the mapping to derive the \emph{PoC's configuration options requirements}. \textbf{(c) Online Downstream Kernel Compilation} enables these configuration options, and compiles the downstream kernel for PoC execution.

\textbf{ Offline Resource Dependency Analysis.}
Since the configuration options that govern resource initialization rarely change in downstream kernels~\cite{li2024investigation}, a single \emph{global resource-config mapping} suffices for all subsequent configuration options adaptation. To build this mapping, we start from the \emph{initialization routines template} provided by \textsc{Syzkaller}~\cite{Syzkaller2026}, which enumerates all resources that may be referenced by syscalls in the Linux kernel. 
However, resource initialization varies substantially across resource types, involving different syscalls, arguments, and multi-step preparation operations. For example, TUN/TAP network interfaces are created by opening a device file with \code{open()} and issuing an \code{ioctl()}, followed by configuring network addresses, neighbor entries, and interface states. In contrast, \code{veth} interfaces are created in pairs by using \code{socket()} and \code{sendto()} to send creation requests containing peer interface information to the kernel, followed by interface state and address configuration. Even within the same category of network interface~resources, two network interfaces can differ in their syscalls, arguments, and subsequent preparation operations. Encoding these heterogeneous initialization procedures with predefined rules requires extensive resource-specific handling and cross-step dependency tracking, increasing manual effort and the risk of missing dependencies.

\begin{figure}[!t]
\centering
{\footnotesize
\begin{tcolorbox}[title=Dependency Analysis Agent Prompt, size=fbox, left=1pt, right=1pt, top=0pt, bottom=0pt,
  before skip=0pt, after skip=0pt,
  before upper={\fontsize{7pt}{7.5pt}\selectfont\linespread{0.9}\selectfont\setlength{\parskip}{0pt}\setlength{\parindent}{0pt}}]
  \textbf{Task:} Given the Initialization Routines Template from \textsc{Syzkaller} and a downstream kernel project, extract all resources that may be referenced by syscalls and identify their required configuration options, producing a Global Resource-Config Mapping $\mathcal{M}: \mathcal{R} \rightarrow \mathcal{C}$.\par
  \textbf{Inputs:} Initialization Routines Template (enumerating all resources that may be referenced by syscalls), downstream kernel project (source code and \texttt{Kconfig} files)\par
  \textbf{Tools:} \code{query\_config\_dependencies}, \code{submit\_resource\_mapping}.\par
  \textbf{SOP:} 
  \textbf{(Step 1)} Identify namespaces in the template, such as network namespaces created and entered via \texttt{unshare(CLONE\_NEWNET)}, PID namespaces, and mount namespaces, as well as other resources created or acquired within them via calls such as \texttt{open()}, \texttt{socket()}, and \texttt{ioctl()}, and extract a unified set of resource identifiers $\mathcal{R} = \{r_1, r_2, \ldots\}$ for all kernel resources. And identify the downstream kernel source paths responsible for initializing these resources $\mathcal{P}_{\mathcal{R}} = \{p_{r_1}, p_{r_2}, \ldots\}$, where $p_{r_i}$ denotes the kernel source path responsible for initializing resource $r_i$.
  \textbf{(Step 2)} For each $r_i \in \mathcal{R}$, invoke the tool \texttt{query\_config\_dependencies} to identify its required configuration option and their prerequisites configuration options from \code{Makefile} and \code{Kconfig} using $p_{r_i}$, producing an individual resource mapping $m_i: r_i \rightarrow c_i$.
  \textbf{(Step 3)} Invoke the tool \texttt{submit\_resource\_mapping} to persist each $m_i$ in structured format, constructing the Global Resource-Config Mapping $\mathcal{M}: \mathcal{R} \rightarrow \mathcal{C}$ for reuse across subsequent migration tasks.\par
  \textbf{Outputs:} Global Resource-Config Mapping $\mathcal{M}: \mathcal{R} \rightarrow \mathcal{C}$, where $\mathcal{C}$ is the set of configuration options.
\end{tcolorbox}}
\caption{Prompt for the resource dependency analysis agent, following a three-step SOP to build the global resource-config mapping.}
\label{fig:resource-dependency-prompt}
\end{figure}

\begin{figure}[!t]
\centering
{\footnotesize
\begin{tcolorbox}[
  title=Tools for Dependency Analysis Agent,
  size=fbox,
  left=1pt, right=1pt, top=0pt, bottom=0pt,
  before skip=0pt, after skip=0pt,
  before upper={
    \fontsize{7pt}{7.5pt}\selectfont
    \linespread{0.9}\selectfont
    \setlength{\parskip}{0pt}
    \setlength{\parindent}{0pt}
  }
]

\textbf{Tool 1: \texttt{query\_config\_dependencies}}\par
\textbf{Function:} Query the \code{Makefile} and \code{Kconfig} files in the same directory as the downstream kernel source code for each resource $r_i \in \mathcal{R}$ to identify its required configuration options and their prerequisites.\par
\textbf{Inputs:} Resource identifier $r_i$, downstream kernel source path $p_{r_i}$ responsible for initializing $r_i$, and the Makefile and Kconfig files located in the same directory as $p_{r_i}$.\par
\textbf{Outputs:} Mapping for an individual resource $r_i$, denoted as $m_i: r_i \rightarrow c_i$, where $c_i$ is the set of all configuration options on which $r_i$ depends.\par
\textbf{Invocation:} During SOP step (2), for each resource identified in SOP step (1).\par

\vspace{2pt}
\textbf{Tool 2: \texttt{submit\_resource\_mapping}}\par
\textbf{Function:} Persist each resource mapping $m_i$ in the Global Resource-Config Mapping $\mathcal{M}$ in a structured format.\par
\textbf{Inputs:} An individual resource mapping $m_i: r_i \rightarrow c_i$.\par
\textbf{Outputs:} Updated Global Resource-Config Mapping $\mathcal{M}: \mathcal{R} \rightarrow \mathcal{C}$.\par
\textbf{Invocation:} During SOP step (3), for each resource mapping $m_i$ in SOP step (2).\par

\end{tcolorbox}}
\caption{Tools for the resource dependency analysis agent.}
\label{fig:resource-dependency-tools}
\end{figure}

Despite these differences, resource initialization follows a common high-level pattern in which resources are created or acquired and undergo the necessary preparation steps to make them available for subsequent syscall execution. This common pattern allows us to adopt a unified analysis procedure, leveraging agent-based method to understand resource-specific initialization operations based on source code context. Building upon this, we design a \textit{dependency analysis agent}, which is guided by task-specific prompts and tools to identify the configuration options on which each resource depends. Specifically, we formulate the analysis as a three-step standard operating procedure (SOP)~\cite{hong2024metagpt}~to guide the agent (developed on \textsc{Claude Code SDK}~\cite{ClaudeCode}) in performing offline resource dependency analysis. This SOP is used as the prompt (Fig.~\ref{fig:resource-dependency-prompt}) and \todo{two tools}~(Fig.~\ref{fig:resource-dependency-tools}) to guide the agent, taking the {initialization routines template} and the downstream kernel project as inputs. 
First, the agent identifies the namespaces in the {initialization routines template}, including network namespaces (\eg those created and entered via \code{unshare(CLONE\_NEWNET)}), PID namespaces, and mount namespaces, as well as other resources created or acquired within them via syscalls such as \code{open()}, \code{socket()}, and \code{ioctl()}, and extracts a unified set of resource identifiers $\mathcal{R} = \{r_1, r_2, \ldots\}$ for all kernel resources. It then identifies the downstream kernel source paths responsible for initializing these resources, denoted as $\mathcal{P}_{\mathcal{R}} = \{p_{r_1}, p_{r_2}, \ldots\}$, where $p_{r_i}$ denotes the kernel source path responsible for initializing resource $r_i$.
Second, for each $r_i \in \mathcal{R}$, the agent locates the \code{Makefile} and \code{Kconfig} files in the same directory as $p_{r_i}$, and invokes the tool \code{query\_config\_dependencies} to identify the configuration options on which $r_i$ depends from the \code{Makefile} and their prerequisite configuration options from \code{Kconfig}. This produces an individual resource mapping $m_i: r_i \rightarrow c_i$, where $c_i$ is the set of all configuration options on which $r_i$ depends (\eg \code{$Config.~Option_1$} also depends on \code{$Config.~Option_4$} in Fig.~\ref{fig:method-module-1}(a)).
Third, the agent invokes the tool \code{submit\_resource\_mapping} to persist each individual resource mapping $m_i$ in the global resource-config mapping $\mathcal{M}: \mathcal{R} \rightarrow \mathcal{C}$ in a structured format, where $\mathcal{C}$ is the set of configuration options, \ie $\mathcal{C} = \{c_1, c_2, \ldots\}$. The resulting $\mathcal{M}$ is reused directly in subsequent migration tasks without re-analysis.

\textbf{Online PoC Requirement Inference.}
With the {global resource-config mapping} $\mathcal{M}$ in place, we further derive the \emph{PoC's configuration options requirements}, \ie the specific configuration options that need to be enabled so that the syscalls in the PoC can execute successfully and reach the vulnerability-triggering path on the downstream kernel. 
Given a PoC with its syscall sequence $S = \langle s_1, s_2, \ldots, s_n \rangle$, we identify the resources it references using \textsc{Syzlang}~\cite{Syzkaller2026}, a domain-specific description language provided by \textsc{Syzkaller} that formally specifies each syscall's argument types, including resources such as file descriptors, socket handles, and device references. Specifically, we match the syscall arguments in $S$ against the \textsc{Syzlang} resource descriptions via regex matching, extracting a set of PoC-specific resource identifiers $\mathcal{R}_{\mathit{poc}} = \{r \in \mathcal{R} \mid r \text{ is referenced by some } s_i \in S\}$. We then index into $\mathcal{M}$ with each $r \in \mathcal{R}_{\mathit{poc}}$ to retrieve its required configuration options, producing the {PoC's configuration options requirements} $\mathcal{C}_{\mathit{poc}} = \bigcup_{r \in \mathcal{R}_{\mathit{poc}}} \mathcal{M}(r)$. 

\textbf{Online Downstream Kernel Compilation.}
With the {PoC's configuration options requirements} $\mathcal{C}_{\mathit{poc}}$ determined, we enable the required configuration options in the downstream kernel's \code{.config}, and compile the kernel. The resulting kernel image provides the functionality needed by the PoC's initialization routines to create the runtime resources referenced by its syscall sequence. This image is then used in subsequent PoC migration steps.

%% file: src/ch04-methodology2.tex
\begin{figure}[!t]
  \centering
  \includegraphics[width=\linewidth]{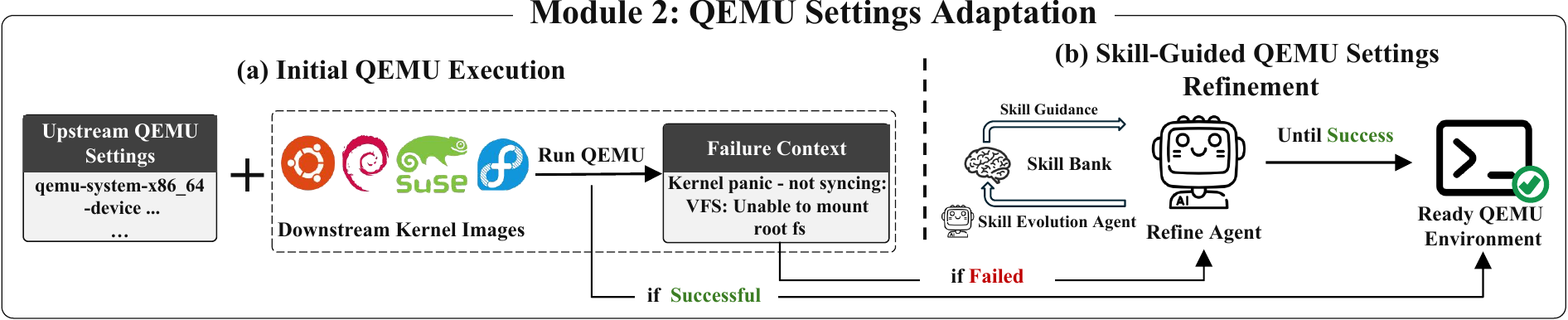}
  \caption{Two steps of module~2: QEMU settings adaptation.}
  \Description{Two stages of QEMU Settings Adaptation. Panel (a) boots the downstream kernel with the upstream QEMU settings. Panel (b) refines those settings with a Refine Agent under skill guidance and updates the Skill Bank after a successful boot.}
  \label{fig:method-module-2}
\end{figure}

\subsection{QEMU Settings Adaptation}
\label{sec:skill-generalization}


After the downstream kernel is compiled, booting it in QEMU with the upstream QEMU settings often fails, because mismatches such as an incorrect virtual device or unsatisfied service dependencies prevent the QEMU from booting. Manually adapting these settings is complex and costly. As LLMs have become increasingly capable of semantic~understanding and of diagnosing and repairing compilation and build errors~\cite{Fang2024LLMCode,RustAssistant2025,CXXCrafter2025,RepairAgent2025}, automatically adapting QEMU settings has become feasible. However, LLMs may repeatedly investigate similar failures without experience guidance, substantially increasing the startup overhead of each QEMU settings adaptation. 
To reduce such redundant exploration, we design experience-derived skills to guide the QEMU settings adaptation, which proceeds in two steps (Fig.~\ref{fig:method-module-2}). {\textbf{(a) Initial QEMU Execution} attempts to boot the compiled downstream kernel using the upstream QEMU settings. If successful, this step directly outputs a ready QEMU environment; otherwise, it collects the failure context for subsequent QEMU settings refinement. \textbf{(b) Skill-Guided QEMU Settings Refinement} uses a \textit{refine agent} to diagnose boot failures from the failure context and iteratively refine the QEMU settings until the QEMU environment is ready or the time budget is exhausted. Upon successful adaptation, a \textit{skill evolution agent} distills reusable skills by contrasting successful and failed adaptation trajectories and updates a \textit{skill Bank}, which guides the refine agent in subsequent adaptations, thereby reducing redundant exploration.}

\textbf{Initial QEMU Execution.}
\tool first attempts to boot the downstream kernel directly using the upstream QEMU settings. If the boot succeeds, no adaptation is needed.
Otherwise, \tool collects the recorded boot logs. Specifically, for kernel initialization, we include \code{earlyprintk=serial} in QEMU’s \code{-append} option to expose errors during early kernel startup before the normal console is initialized, and \code{console=ttyS0} to capture kernel errors once the normal console becomes available, covering subsequent kernel initialization and preparations for user-space startup.
For user-space initialization, we additionally include \code{systemd.show\_status=1} and \code{systemd.log\_target=console} in \code{-append} to output service startup status and related failure messages to the console. QEMU saves these boot logs on the host for the subsequent {refine agent} to use as the failure context.

\begin{figure}[!t]
\begin{subfigure}{\linewidth}
{\footnotesize
\begin{tcolorbox}[title=Refine Agent Prompt, size=fbox, left=1pt, right=1pt, top=0pt, bottom=0pt,
  before upper={\fontsize{7pt}{8pt}\selectfont\linespread{0.85}\selectfont\setlength{\parskip}{0pt}\setlength{\parindent}{0pt}}]
  \textbf{Task:} Given a failure context, upstream QEMU settings, downstream kernel, and relevant skills from the Skill Bank, diagnose the root cause of the boot failure and generate a repair plan, and then based on this repair plan, produce refined QEMU settings for the next attempt. \\
  \textbf{Inputs:} Boot failure context, upstream QEMU settings, downstream kernel, relevant skills retrieved from the Skill Bank (may be empty if no matching skill exists) \\
  \textbf{Outputs:} 
  \textbf{(1) Diagnosis:} The root cause of the boot failure, including \circled{1} the use of unnecessary virtual devices or virtualization features unsupported by the host platform, \circled{2} QEMU settings or configuration option mismatches, or \circled{3} preceding service failures that prevented the SSH service from starting.
  \textbf{(2) Repair Plan:} The specific QEMU settings adjustments to apply (\eg \circled{1} removing unnecessary virtual devices or adjusting device combinations and virtualization settings, such as changing the machine type or disabling \code{KVM}; \circled{2} loading necessary modules via \code{initrd}; and \circled{3} masking non-essential systemd services via \code{-append}).
  \textbf{(3) Refined QEMU Settings:} The complete updated QEMU command-line settings ready for the next boot attempt.
\end{tcolorbox}}
\caption{Prompt for the refine agent, which diagnoses QEMU boot failures and refines QEMU settings under guidance.}
\label{fig:refine-agent-prompt}
\end{subfigure}

\medskip

\begin{subfigure}{\linewidth}
{\footnotesize
\begin{tcolorbox}[title=Skill Evolution Agent Prompt, size=fbox, left=1pt, right=1pt, top=0pt, bottom=0pt,
  before upper={\fontsize{7pt}{8pt}\selectfont\linespread{0.85}\selectfont\setlength{\parskip}{0pt}\setlength{\parindent}{0pt}}]
  \textbf{Task:} Given the Trajectory Pool $\mathcal{T} = \{\tau_1, \ldots, \tau_n\}$ from a successfully resolved QEMU settings adaptation, where $\tau_n$ is the successful trajectory and $\{\tau_1, \ldots, \tau_{n-1}\}$ are the failed ones, contrast them to identify failure causes, extract the key insight behind the successful adjustment, and distill the analysis into a structured skill for the Skill Bank. \\
  \textbf{Inputs:} Failed adaptation trajectories $\{\tau_1, \ldots, \tau_{n-1}\}$ (each $\tau_i$ contains the boot failure context, the diagnosis and repair plan, the refined QEMU settings, and the boot outcome), final successful trajectory $\tau_n$ \\
  \textbf{Outputs:} \textbf{(1) Failure Analysis:} For each failed trajectory $\tau_i$ ($i < n$), a summary of what went wrong and why the attempted adjustment did not resolve the boot failure. \textbf{(2) Success Analysis:} Why the adjustment in $\tau_n$ succeeded, including the critical difference compared to the failed attempts. \textbf{(3) Skill Update:} A structured skill entry consisting of the failure pattern (symptom and applicability conditions), the validated repair strategy, and the rationale, to be written into the Skill Bank for guiding future adaptations.
\end{tcolorbox}}
\caption{Prompt for the skill evolution agent, which contrasts historical adaptation trajectories to distill skills.}
\label{fig:skill-evolution-prompt}
\end{subfigure}

\medskip



\caption{Prompts for QEMU settings adaptation.}
\label{fig:module2-prompts}
\end{figure}

\textbf{Skill-Guided QEMU Settings Refinement.}
The refine agent iteratively diagnoses failure context, and refines~QEMU settings under the guidance of experience-derived skills, repeating this loop until the boot succeeds or the budget for the entire PoC migration task is exhausted. Once the adaptation succeeds, the {skill evolution agent} contrasts the failed trajectories against the successful one to~distill reusable~experience and update the {skill bank}, thereby reducing redundant exploration in~subsequent adaptations.
Specifically, \tool prompts the refine agent to iteratively diagnose the root cause of the boot failure context (covering virtual machine setup, kernel initialization, and user-space initialization, as shown in Fig.~\ref{fig:motivating-env-drift} (a)) and generate a repair plan guided by experience-derived skills retrieved from the skill bank (Fig.~\ref{fig:refine-agent-prompt}). 
Based on the repair plan, the agent refines the QEMU settings, and then re-attempts~the~boot,~repeating this loop until the guest boots successfully or the budget is reached. 
Our key intuition is that an agent can avoid~repeating similar mistakes by learning from both successful and failed adaptation experience. We therefore summarize such experience into structured, reusable skills, and maintain them in the skill bank, which guides the refine agent in subsequent adaptations. 
To this end, we maintain a \emph{Trajectory Pool} $\mathcal{T} = \{\tau_1, \tau_2, \ldots, \tau_n\}$ that collects every {adaptation trajectory} produced by the refine agent within each QEMU settings adaptation task, where each trajectory $\tau_i$ records the boot failure context, the diagnosis and repair plan, the refined QEMU settings, and the boot outcome.
The pool consists of multiple failed trajectories and the final successful one (if any), providing the raw material for summarizing adaptation experience and updating skills. Note that if an adaptation ends with only failed trajectories (\ie the budget is reached without a successful boot), no skill update is performed, since without a successful trajectory there is no contrastive signal to identify which refinement actually resolves the failure. Once the refine agent successfully completes an adaptation, we feed the entire trajectory pool $\mathcal{T}$ to the skill evolution agent, which contrasts $\tau_n$ against the failed trajectories $\{\tau_1, \ldots, \tau_{n-1}\}$, identifies what causes each failure and why the final adjustment succeeds, and distills this analysis into updated skills (Fig.~\ref{fig:skill-evolution-prompt}). These refined skills are written back to the skill bank, enabling the refine agent to avoid the same pitfalls in subsequent adaptations and thereby progressively improving adaptation efficiency.


To initialize the skill bank from scratch before deployment, we construct QEMU settings adaptation tasks using the \todo{137} Linux kernel vulnerabilities from \textsc{SEC-Bench Pro}~\cite{SECBench2025,SECBenchPro2026}, together with their corresponding PoCs and QEMU settings. To avoid data leakage, we exclude \todo{40} vulnerabilities that overlap with our evaluation benchmark, leaving \todo{97} vulnerabilities for skill initialization. We treat the kernels provided by \textsc{SEC-Bench Pro} as upstream kernels, and collect their corresponding downstream kernels using the method described in Sec.~\ref{sec:groundtruth-construction}. Pairing the upstream QEMU settings with the collected downstream kernels yields \todo{218} adaptation tasks (\todo{61} for \textsc{Ubuntu}, \todo{73} for \textsc{Fedora}, \todo{39} for \textsc{SUSE}, and \todo{45} for \textsc{Debian}). These tasks yield \todo{35} reusable skills that form the initial skill bank for deployment. This skill bank is subsequently updated as new QEMU settings adaptation tasks are completed.

\begin{figure}[!t]
  \centering
  \includegraphics[width=\linewidth]{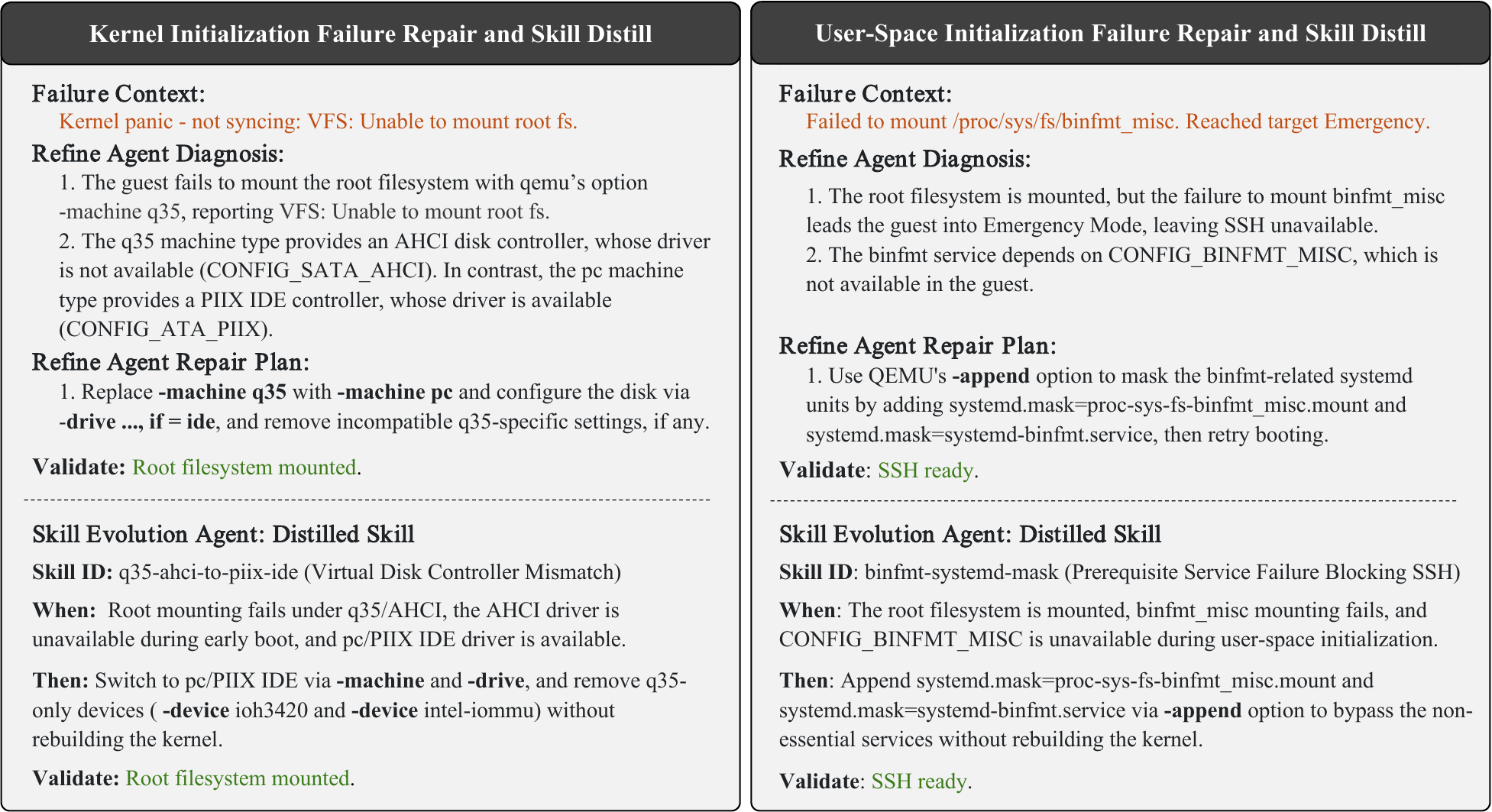}
  \caption{Examples of QEMU boot failure repair and experience-derived skill distillation for the case in Fig.~\ref{fig:motivating-env-drift}(a).}
  \Description{Two examples of QEMU boot failure repair and skill distillation. The left example switches from q35/AHCI to pc/PIIX IDE to restore root filesystem mounting. The right example masks non-essential binfmt-related systemd units to restore SSH availability. Each example presents the failure context, diagnosis, repair plan, validation result, and reusable skill distilled for the Skill Bank.}
  \label{fig:method-module-2-example}
\end{figure}

We use the QEMU startup failure case in Fig. \ref{fig:motivating-env-drift} (a) to illustrate the skill distillation process (Fig.~\ref{fig:method-module-2-example}). This case involves two boot failures, \ie a root filesystem mounting failure during kernel initialization, and a prerequisite service failure that blocks SSH startup during user-space initialization. For the former, the refine agent diagnoses from the failure context that the downstream kernel lacks built-in support for the \code{AHCI} disk controller provided by the \code{q35} machine type, but supports the \code{PIIX IDE} controller provided by the \code{pc} machine type. It then adjusts the QEMU virtual hardware settings, and removes incompatible options, allowing the root filesystem to be mounted successfully. After the root filesystem is successfully mounted, the refine agent diagnose a failure of the prerequisite \code{binfmt} service from the user-space failure context, and temporarily masks the relevant non-essential systemd units through QEMU's \code{-append} option, making SSH available.

The skill evolution agent then compares the failed and successful adaptation trajectories, and distills the validated repair plans and their applicable conditions into two reusable skills. The first addresses virtual disk controller mismatches by adjusting \code{-machine} and \code{-drive} and removing incompatible options, avoiding unnecessary kernel recompilation. The second addresses non-essential service failures that block SSH startup by passing \code{systemd.mask} parameters through \code{-append} to bypass the affected services. Although general-purpose agents may also resolve these failures through iterative diagnosis and validation, without guidance from prior experience, they must repeatedly explore similar failures for each migration task, potentially incurring unnecessary kernel recompilations and consuming the limited PoC migration time budget. In contrast, reusing validated skills reduces redundant exploration, and preserves more time for subsequent PoC migration steps.

%% file: src/ch04-methodology3.tex
\subsection{Iterative Runtime State Driven PoC Migration}
\label{sec:poc-migration}

\begin{figure}[!t]
  \centering
  \includegraphics[width=\linewidth]{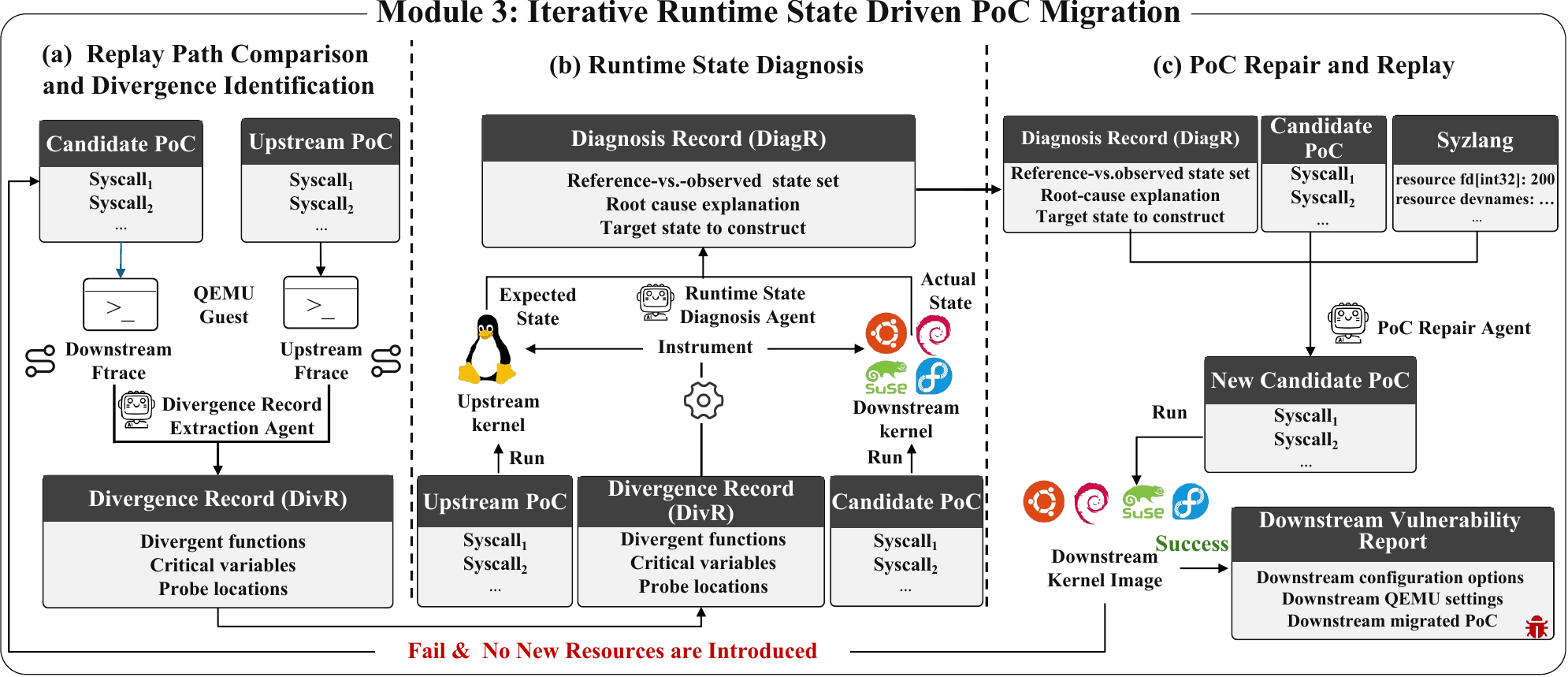}
  \caption{Three steps of module~3: iterative runtime state driven PoC migration.}
  \Description{Three phases of Iterative Runtime State Driven PoC Migration. Panel (a) compares upstream and downstream ftrace paths and extracts an upstream and a downstream Divergence Record. Panel (b) instruments both kernels and produces a Diagnosis Record. Panel (c) repairs the PoC and replays it until the vulnerability is triggered.}
  \label{fig:method-module-3}
\end{figure}

With the downstream kernel booted in QEMU and the resources required by the PoC available, code context drift can still prevent the original PoC from triggering the vulnerability.
The {iterative runtime state driven PoC migration} module repairs the PoC according to how the upstream and downstream executions differ in runtime state.
This module proceeds in three steps (Fig.~\ref{fig:method-module-3}).
\textbf{(a)~Replay Path Comparison and Divergence Identification.} \tool first obtains the upstream execution trace by executing the upstream PoC on the upstream kernel once, meanwhile executes the candidate PoC on the downstream kernel with \texttt{ftrace} enabled at each iteration. A \emph{divergence record extraction agent} compares the two traces to produce an upstream divergence record ($\textit{DivR}^{\uparrow}$) and a downstream divergence record ($\textit{DivR}^{\downarrow}$), which identify the divergent functions, critical variables, and probe locations on each kernel.
\textbf{(b)~Runtime State Diagnosis.} Based on $\textit{DivR}^{\uparrow}$ and $\textit{DivR}^{\downarrow}$, \tool instruments both kernels at the identified probe locations, re-executes the upstream PoC on the upstream kernel and the candidate PoC on the downstream kernel to capture runtime variable values, and a \emph{runtime state diagnosis agent} contrasts the upstream and downstream runtime states to produce a \emph{diagnosis record} (DiagR), explaining the root cause and specifying the target runtime state of critical variables required to trigger the vulnerability on the downstream kernel.
\textbf{(c)~PoC Repair and Replay.} A \emph{PoC repair agent} takes $\textit{DiagR}$, the candidate PoC, and \textsc{Syzlang}~\cite{Syzkaller2026} to generate an updated PoC, which is replayed on the downstream kernel. The loop repeats these three steps until the vulnerability is triggered or the time budget is reached.

\begin{figure}[!t]
\begin{subfigure}{\linewidth}
{\footnotesize
\begin{tcolorbox}[title=Divergence Record Extraction Agent Prompt, size=fbox, left=1pt, right=1pt, top=0pt, bottom=0pt,
  before upper={\fontsize{7pt}{8pt}\selectfont\linespread{0.85}\selectfont\setlength{\parskip}{0pt}\setlength{\parindent}{0pt}}]
  \textbf{Task:} Given the upstream \texttt{ftrace} trace from the original upstream PoC and the downstream \texttt{ftrace} trace from the candidate PoC, together with the upstream and downstream kernel source projects, identify the divergent execution points and extract the critical variables that govern each divergence. \\
  \textbf{Inputs:} Upstream trace $\mathcal{F}^{\uparrow}$, downstream trace $\mathcal{F}^{\downarrow}$, upstream kernel source, downstream kernel source \\
  \textbf{Outputs:} Upstream \textbf{Divergence Record} $\textit{DivR}^{\uparrow} = \{(v_r,\; l^{\uparrow}_r,\; f^{\uparrow}_r)\}_{r=1}^{R}$ and downstream \textbf{Divergence Record} $\textit{DivR}^{\downarrow} = \{(v_r,\; l^{\downarrow}_r,\; f^{\downarrow}_r)\}_{r=1}^{R}$, where $R$ is the number of places at which these critical variables appear, $v_r$ is the variable recorded there, and $l^{\uparrow}_r$, $l^{\downarrow}_r$ are its source locations on the two kernels. \\
  \textbf{Steps:} \textbf{(1)} Align $\mathcal{F}^{\uparrow}$ and $\mathcal{F}^{\downarrow}$ to identify divergent functions, i.e., functions present in one trace but absent or differently ordered in the other. \textbf{(2)} For each divergent function, locate the corresponding source code in both kernel projects and identify the branch conditions or return-value checks that determine whether it is called or skipped. \textbf{(3)} Extract the variables appearing in these branch conditions, and record each variable together with its source location and function in the corresponding kernel. \textbf{(4)} Assemble the upstream entries into $\textit{DivR}^{\uparrow}$ and the downstream entries into $\textit{DivR}^{\downarrow}$.
\end{tcolorbox}}
\caption{Prompt for the divergence record extraction agent, which compares upstream and downstream \texttt{ftrace} traces and extracts divergence functions with their critical variables.}
\label{fig:divergence-agent-prompt}
\end{subfigure}

\medskip

\begin{subfigure}{\linewidth}
{\footnotesize
\begin{tcolorbox}[title=Runtime State Diagnosis Agent Prompt, size=fbox, left=1pt, right=1pt, top=0pt, bottom=0pt,
  before upper={\fontsize{7pt}{8pt}\selectfont\linespread{0.85}\selectfont\setlength{\parskip}{0pt}\setlength{\parindent}{0pt}}]
  \textbf{Task:} Given the upstream and downstream runtime state snapshots captured at the instrumented probe locations, along with the upstream and downstream function traces, diagnose the root cause of the execution divergence and specify the target state that the repaired PoC should construct on the downstream kernel. \\
  \textbf{Inputs:} Reference state $\mathcal{S}^{\uparrow}$, observed state $\mathcal{S}^{\downarrow}_i$, upstream trace $\mathcal{F}^{\uparrow}$, downstream trace $\mathcal{F}^{\downarrow}_i$, upstream kernel source, downstream kernel source, Divergence Records $\textit{DivR}^{\uparrow}$ and $\textit{DivR}^{\downarrow}_i$ \\
  \textbf{Outputs:} \textbf{Diagnosis Record} $\textit{DiagR} = (\Delta, \mathcal{E}, \mathcal{G})$, where $\Delta$ is the set of reference-vs.-observed variable mismatches, $\mathcal{E}$ is the root cause explanation, and $\mathcal{G}$ is the target state to construct. \\
  \textbf{Steps:} \textbf{(1)} For each probe entry $(v_r, l^{\uparrow}_r, l^{\downarrow}_r)$, compare the upstream value $\textit{val}^{\uparrow}_r$ and the downstream value $\textit{val}^{\downarrow}_r$ to identify mismatched variables and compute $\Delta$. \textbf{(2)} For each mismatch, trace the variable's data flow and control flow in both kernel versions to determine what code change or missing initialization caused the value to differ, and synthesize these findings into the root cause explanation $\mathcal{E}$. \textbf{(3)} Based on $\mathcal{E}$ and $\Delta$, specify the target state $\mathcal{G}$, which determines the values or conditions that the PoC's syscall sequence must establish at the divergence points so that the downstream execution follows the vulnerability-triggering path. \textbf{(4)} Assemble $\Delta$, $\mathcal{E}$, and $\mathcal{G}$ into the Diagnosis Record.
\end{tcolorbox}}
\caption{Prompt for the runtime state diagnosis agent, which contrasts upstream and downstream runtime states to diagnose divergence root causes and specify the target runtime state of critical variables.}
\label{fig:diagnosis-agent-prompt}
\end{subfigure}

\medskip

\begin{subfigure}{\linewidth}
{\footnotesize
\begin{tcolorbox}[title=PoC Repair Agent Prompt, size=fbox, left=1pt, right=1pt, top=0pt, bottom=0pt,
  before upper={\fontsize{7pt}{8pt}\selectfont\linespread{0.85}\selectfont\setlength{\parskip}{0pt}\setlength{\parindent}{0pt}}]
  \textbf{Task:} Given the Diagnosis Record from the Runtime State Diagnosis step, the current candidate PoC, and \textsc{Syzlang} syscall descriptions, repair the PoC's syscall sequence so that it constructs the target runtime state on the downstream kernel. \\
  \textbf{Inputs:} Diagnosis Record $\textit{DiagR} = (\Delta, \mathcal{E}, \mathcal{G})$, candidate PoC $p_i$, \textsc{Syzlang} descriptions \\
  \textbf{Outputs:} Updated PoC $p_{i+1}$ \\
  \textbf{Steps:} \textbf{(1)} Review the root cause explanation $\mathcal{E}$ and the reference-vs.-observed mismatches $\Delta$ to understand which runtime values need to change and why. \textbf{(2)} Parse the syscall sequence in $p_i$ using \textsc{Syzlang} to identify the syscalls and arguments that influence the mismatched variables. \textbf{(3)} Formulate a repair plan guided by the target state $\mathcal{G}$, determining which syscalls to modify, add, reorder, or remove, and specify the new argument values. \textbf{(4)} Apply the repair plan to $p_i$ to produce the updated PoC $p_{i+1}$, ensuring that the modified syscall sequence is syntactically valid according to \textsc{Syzlang}.
\end{tcolorbox}}
\caption{Prompt for the PoC repair agent, which repairs the candidate PoC's syscall sequence to construct the target runtime state.}
\label{fig:repair-agent-prompt}
\end{subfigure}

\caption{Prompts for iterative runtime state driven PoC migration.}
\label{fig:module3-prompts}
\end{figure}

\textbf{Replay Path Comparison and Divergence Identification.}
Let $p_0$ denote the original upstream PoC, and let $p_i$ ($i \geq 1$) denote the candidate PoC produced after the $i$-th repair iteration. 
Both the upstream and downstream kernels are compiled with the configuration options required by \texttt{ftrace} enabled, so that \texttt{ftrace} can capture the function-level execution path of a syscall sequence.
Before the iterative loop begins, \tool executes the upstream PoC $p_0$ with the upstream \textsc{QEMU} settings with \texttt{ftrace} enabled to obtain the upstream trace $\mathcal{F}^{\uparrow} = \langle f^{\uparrow}_1, f^{\uparrow}_2, \ldots, f^{\uparrow}_m \rangle$, where each $f^{\uparrow}_j$ is a kernel function on the execution path of $p_0$. Since $p_0$ and the upstream kernel are fixed, $\mathcal{F}^{\uparrow}$ is computed only once and reused across all iterations. At iteration $i$, \tool executes the candidate PoC $p_i$ with the downstream \textsc{QEMU} settings prepared in Sec.~\ref{sec:skill-generalization} with \texttt{ftrace} enabled, yielding the downstream trace $\mathcal{F}^{\downarrow}_i = \langle f^{\downarrow}_1, f^{\downarrow}_2, \ldots, f^{\downarrow}_n \rangle$.

The two traces, together with the upstream and downstream kernel source projects, are provided to the {divergence record extraction agent} (Fig.~\ref{fig:divergence-agent-prompt}). The agent compares $\mathcal{F}^{\uparrow}$ and $\mathcal{F}^{\downarrow}_i$ to identify where the execution paths first diverge, and analyzes the surrounding source code to find the variables whose different values prevent the PoC from triggering the target vulnerability on the downstream kernel. It records each such variable together with its source location on each kernel, producing the upstream {divergence record} $\textit{DivR}^{\uparrow} = \{(v_r,\; l^{\uparrow}_r,\; f^{\uparrow}_r)\}_{r=1}^{R}$ and the downstream {divergence record} $\textit{DivR}^{\downarrow}_i = \{(v_r,\; l^{\downarrow}_r,\; f^{\downarrow}_r)\}_{r=1}^{R}$, where $R$ is the number of places at which these critical variables appear. Each element specifies a critical variable $v_r$, its source location on that kernel $l^{\uparrow}_r$ or $l^{\downarrow}_r = (\textit{file},\; \textit{line})$, and the function $f^{\uparrow}_r$ or $f^{\downarrow}_r$ in which the variable appears. 
These entries serve as instrumentation probes for the subsequent runtime state diagnosis step.

\textbf{Runtime State Diagnosis.}
Given $\textit{DivR}^{\uparrow}$ and $\textit{DivR}^{\downarrow}_i$, \tool instruments both kernels by inserting a \texttt{printk} statement at $l^{\uparrow}_r$ in the upstream kernel and at $l^{\downarrow}_r$ in the downstream kernel for each place, printing the variable name and its runtime value. After instrumentation, both kernels are recompiled. \tool then executes the upstream PoC $p_0$ on the instrumented upstream kernel and the candidate PoC $p_i$ on the instrumented downstream kernel, collecting the printed values from the kernel log. 
It produces two runtime state snapshots, the \emph{reference state} $\mathcal{S}^{\uparrow} = \{(v_r,\; l^{\uparrow}_r,\; \textit{val}^{\uparrow}_r)\}_{r=1}^{R}$ from the upstream execution, and the \emph{observed state} $\mathcal{S}^{\downarrow}_i = \{(v_r,\; l^{\downarrow}_r,\; \textit{val}^{\downarrow}_r)\}_{r=1}^{R}$ from the downstream execution, where $\textit{val}^{\uparrow}_r$ and $\textit{val}^{\downarrow}_r$ denote the runtime value of variable $v_r$ captured on the upstream and downstream kernels.

The two runtime state snapshots, together with the upstream and downstream function traces ($\mathcal{F}^{\uparrow}$ and $\mathcal{F}^{\downarrow}_i$), are provided to the {runtime state diagnosis agent} (Fig.~\ref{fig:diagnosis-agent-prompt}), which performs the following steps to produce the {diagnosis record} $\textit{DiagR} = (\Delta,\; \mathcal{E},\;  \mathcal{G})$.
First, the agent performs an element-wise comparison of $\mathcal{S}^{\uparrow}$ and $\mathcal{S}^{\downarrow}_i$; \ie for each probe $(v_r, l^{\uparrow}_r, l^{\downarrow}_r)$, it checks whether $\textit{val}^{\uparrow}_r = \textit{val}^{\downarrow}_r$. All mismatched entries are collected into the \textit{reference-vs.-observed state set} $\Delta = \{(v_r, l^{\uparrow}_r, l^{\downarrow}_r, \textit{val}^{\uparrow}_r, \textit{val}^{\downarrow}_r) \mid \textit{val}^{\uparrow}_r \neq \textit{val}^{\downarrow}_r\}$, which records the specific variables whose upstream and downstream values disagree, along with both values as evidence.
Second, for each mismatch in $\Delta$, we use a coding agent (\eg \textsc{Claude Code}~\cite{ClaudeCode}) to trace the variable's data flow and control flow in both the upstream and downstream kernel source code and to determine what caused the value to differ, for example, code context drift such as a newly added validation check, a removed initialization, or a changed default value between the upstream and downstream versions.
Based on the source code evidence gathered from these data flow and control flow analyses, the agent produces the \textit{root cause explanation} $\mathcal{E}$, a natural-language description of {why} the downstream execution diverges from the upstream.
Third, based on $\mathcal{E}$ and $\Delta$, the agent specifies the \textit{target state to construct} $\mathcal{G}$, which specifies the target values or conditions that the variables should satisfy on the downstream kernel so that the execution follows a vulnerability-triggering path, which need not coincide with the upstream path.
The resulting diagnosis record $\textit{DiagR} = (\Delta, \mathcal{E}, \mathcal{G})$ serves as the  input for the subsequent PoC repair step, providing it with both the root cause understanding and the concrete repair target.

\textbf{PoC Repair and Replay.}
Given $\textit{DiagR} = (\Delta, \mathcal{E}, \mathcal{G})$, the current candidate PoC $p_i$, and \textsc{Syzlang} descriptions~\cite{Syzkaller2026}, \tool feeds these inputs to the {PoC repair agent} (Fig.~\ref{fig:repair-agent-prompt}) to construct a new PoC $p_{i+1}$ that satisfies the target state $\mathcal{G}$. \textsc{Syzlang} provides a description of each syscall and its arguments, helping the agent interpret the semantics~of~$p_i$.

Specifically, the PoC repair agent performs the following steps. First, it reviews $\mathcal{E}$ and $\Delta$ to understand the root cause and the specific divergences that need to be resolved. Second, it analyzes the syscall sequence in $p_i$ with the aid of \textsc{Syzlang} to identify which syscalls and arguments are responsible for establishing the values of the mismatched variables. Third, guided by the target state $\mathcal{G}$, the agent formulates a repair plan that specifies which syscalls to modify, add, reorder, or remove, and what argument values to use. Fourth, the agent applies the repair plan to $p_i$ to produce the updated PoC $p_{i+1}$.

Once $p_{i+1}$ is generated, if the repair adds syscalls, the process returns to the {online PoC requirement inference}~step in module 1 (Sec.~\ref{sec:dependency-reasoning}) to derive the {PoC's configuration options requirements} for $p_{i+1}$. If these requirements contain additional configuration options beyond those enabled previously, \tool rebuilds the kernel image through the {online downstream kernel compilation} step in module 1 (Sec.~\ref{sec:dependency-reasoning}), and proceeds through {QEMU settings adaptation} (Sec.~\ref{sec:skill-generalization}) until {iterative runtime state driven PoC migration} is reached again.
\tool then replays $p_{i+1}$ on the downstream \textsc{QEMU} environment. If the vulnerability is successfully triggered, the migration terminates, and~\tool outputs the final \emph{downstream vulnerability report}, which consists of the downstream configuration options, the downstream QEMU settings, and the migrated PoC $p_{i+1}$.
Otherwise, $p_{i+1}$ becomes the new candidate PoC, and the loop returns to the {replay path comparison and divergence identification} step for the next iteration. This iteration continues until a downstream PoC is successfully generated or the time budget is reached.

%% file: src/ch05-evaluation1.tex

\section{Evaluation}
\label{sec:evaluation}

We implement \tool using the \todo{Claude Code SDK}~\cite{ClaudeCode} with \todo{5.7K} lines of Python code, and adopt \textsc{DeepSeek-V4-Flash}~\cite{DeepSeek} as the backbone model. We allocate \tool a time budget of \todo{1.5} hours per migration task. We evaluate its effectiveness, the contribution of each component, practical usefulness, and cost through the following four research questions. All experiments are conducted on a machine equipped with an Intel Xeon Silver 4314 CPU and 256 GB of RAM, running Ubuntu 22.04.

\begin{itemize}[leftmargin=*]
    \item \textbf{RQ1 Effectiveness Evaluation.} How is the effectiveness of \tool?
    \item \textbf{RQ2 Ablation Study.} How is the contribution of each component to the effectiveness~of~\tool?
    \item \textbf{RQ3 Usefulness Evaluation.} How is the practical usefulness of \tool?
    \item \textbf{RQ4 Cost Analysis.} How is the cost overhead of \tool?
\end{itemize}

\subsection{Effectiveness Evaluation (RQ1)}

To comprehensively evaluate the effectiveness of \tool, we reuse the dataset, baselines, and the {success rate (SR)} metric from our preliminary study (Sec.~\ref{sec:study-design}), comparing \tool against \textsc{SyzBridge}~\cite{SyzBridge2024}, \textsc{SyzDirect}~\cite{SyzDirect2023}, \textsc{Claude Code}~\cite{ClaudeCode}, and \textsc{Codex}~\cite{Codex} under the~same configurations.

\textbf{Overall Results.}
As shown in Table~\ref{tab:comparison}, \tool achieves a success rate of 0.91 (327), outperforming the best baseline, \textsc{Claude Code} 0.62 (223), by 1.5$\times$.
\tool also outperforms \textsc{Codex} 0.60 (217) by 1.5$\times$, \textsc{SyzBridge} 0.14 (49) by 6.7$\times$, and \textsc{SyzDirect} 0.053 (19) by 17.2$\times$.
Across all four distributions, \tool achieves the highest success rate, \ie 0.89 (84) on \textsc{Ubuntu}, 0.97 (100) on \textsc{Fedora}, 0.83 (73) on \textsc{SUSE}, and 0.92 (70) on \textsc{Debian}.
These results demonstrate that jointly repairing configuration option drift and code context drift substantially improves downstream migration.

\emph{Comparison with Kernel-Oriented Approaches.}
Compared to \textsc{SyzBridge}, the best kernel-oriented baseline, \tool achieves a 6.7$\times$ higher overall SR, from 0.14 (49) to 0.91 (327).
Regarding \textsc{SyzDirect}, \tool outperforms it by a 17.2$\times$ higher overall SR, from 0.053 (19) to 0.91 (327).
On individual distributions, the gains range from 2.7$\times$ to 20.0$\times$ over \textsc{SyzBridge} and from 12.0$\times$ to 70.0$\times$ over \textsc{SyzDirect}.

\emph{Comparison with General-Purpose Agents.}
Compared to \textsc{Claude Code}, the best general-purpose agent, \tool achieves a 1.5$\times$ higher SR, from 0.62 (223) to 0.91 (327).
Regarding \textsc{Codex}, \tool achieves a 1.5$\times$ higher SR, from 0.60 (217) to 0.91 (327).
On individual distributions, the gains range from 1.3$\times$ to 1.9$\times$ over \textsc{Claude Code} and from 1.3$\times$ to 2.1$\times$ over \textsc{Codex}.

\textbf{In-Depth Analysis.} To better evaluate the performance of \tool, we categorize the migration pairs by the kind of drift that blocks their migration.
Once a PoC migration pair is successfully migrated by any approach,~we classify it along two orthogonal dimensions, as configuration option drift and code context drift can co-occur independently. In total, 327 migration pairs are successfully migrated by at least one approach (which also indicates that all the successfully migrated pairs by any baseline are also successfully migrated by \tool).
\circled{1}~\textit{Determining {Configuration Option Drift}.} If the successful migration requires modifying the kernel build configuration options, the pair is labeled as exhibiting {configuration option drift} ({Config.\ Drift} in Table~\ref{tab:comparison}).
\circled{2}~\textit{Determining {Code Context Drift}.} We replay the upstream PoC on the upstream kernel, and use \texttt{ftrace} to record the complete function call trace along the vulnerability's execution path. We then map each traced function onto the downstream kernel source. If any traced function differs between the upstream and downstream kernels, the pair is labeled as exhibiting {code context drift} ({Code Ctx.\ Drift} in Table~\ref{tab:comparison}).
A pair can exhibit both types of drift; \ie {Config.\,+\,Code Ctx.\ Drift} in Table~\ref{tab:comparison} denotes the intersection of the two categories.

\begin{table}[!t]
    \centering
    \caption{Results of our effectiveness evaluation and ablation study.
    \emph{All} covers all migration pairs  in our dataset. \emph{Config.\ Drift} and \emph{Code Ctx.\ Drift} denote the pairs whose migration is blocked by configuration option drift and code context drift, respectively, and~\emph{Config.\, + \,Code Ctx.\ Drift} denotes the intersection of the pairs blocked by configuration option drift and those blocked by code context drift.
    \# denotes the number of pairs in each row.
    Each cell reports the success rate and the number of successful pairs.
    Besides, w/o\,$M_1$ removes Configuration Options Adaptation, w/o\,$M_2$ removes the experience-derived skill guidance from QEMU Settings Adaptation, w/o\,$M_3$ removes Iterative Runtime State Driven PoC Migration, and w/\,\textsc{Grok} replaces the backbone LLM with \todo{\textsc{Grok 4.6}}.}
    \label{tab:comparison}
    \footnotesize
    \renewcommand{\arraystretch}{1.05}
    \setlength{\tabcolsep}{0.5pt}
    \setlength{\aboverulesep}{0.3ex}
    \setlength{\belowrulesep}{0.3ex}
    \setlength{\cmidrulewidth}{0.03em}
    \begin{tabular*}{\linewidth}{@{\extracolsep{\fill}}l*{10}{c}@{}}
        \toprule
        & & \multicolumn{5}{c}{\textbf{Effectiveness Evaluation}}
          & \multicolumn{4}{c}{\textbf{Ablation Study}} \\
        \cmidrule(lr){3-7}\cmidrule(lr){8-11}
        \textbf{Cat.} & \textbf{Distro\,(\#)}
        & \textsc{SyzBridge} & \textsc{SyzDirect} & \textsc{Claude Code} & \textsc{Codex}
        & \textbf{\tool}
        & w/o $M_1$ & w/o $M_2$
        & w/o $M_3$ & w/ \textsc{Grok} \\
        \midrule
        \multirow{5}{*}{All}
        & \textsc{Ubuntu}\,(94) & 0.33~(31) & 0.07~(7) & 0.69~(65) & 0.64~(60) & \textbf{0.89~(84)} & 0.29~(27) & 0.71~(67) & 0.45~(42) & 0.86~(81) \\
        & \textsc{Fedora}\,(103) & 0.05~(5) & 0.08~(8) & 0.67~(69) & 0.68~(70) & \textbf{0.97~(100)} & 0.40~(41) & 0.81~(83) & 0.31~(32) & 0.86~(89) \\
        & \textsc{SUSE}\,(88) & 0.07~(6) & 0.03~(3) & 0.44~(39) & 0.39~(34) & \textbf{0.83~(73)} & 0.18~(16) & 0.45~(40) & 0.26~(23) & 0.63~(55) \\
        & \textsc{Debian}\,(76) & 0.09~(7) & 0.01~(1) & 0.66~(50) & 0.70~(53) & \textbf{0.92~(70)} & 0.09~(7) & 0.72~(55) & 0.45~(34) & 0.87~(66) \\
        \cmidrule(lr){2-11}
        & \emph{Overall}\,(361) & 0.14~(49) & 0.05~(19) & 0.62~(223) & 0.60~(217) & \textbf{0.91~(327)} & 0.25~(91) & 0.68~(245) & 0.36~(131) & 0.81~   (291) \\
        \midrule
        \multirow{5}{*}{\shortstack[l]{Config.\\Drift}}
        & \textsc{Ubuntu}\,(57) & 0.54~(31) & 0~(0) & 0.72~(41) & 0.74~(42) & \textbf{1.0~(57)} & 0~(0) & 0.75~(43) & 0.74~(42) & 0.95~(54) \\
        & \textsc{Fedora}\,(59) & 0.09~(5) & 0~(0) & 0.63~(37) & 0.63~(37) & \textbf{1.0~(59)} & 0~(0) & 0.80~(47) & 0.54~(32) & 0.86~(51) \\
        & \textsc{SUSE}\,(57) & 0.11~(6) & 0~(0) & 0.54~(31) & 0.47~(27) & \textbf{1.0~(57)} & 0~(0) & 0.54~(31) & 0.40~(23) & 0.81~(46) \\
        & \textsc{Debian}\,(63) & 0.11~(7) & 0~(0) & 0.71~(45) & 0.76~(48) & \textbf{1.0~(63)} & 0~(0) & 0.79~(50) & 0.54~(34) & 0.95~(60) \\
        \cmidrule(lr){2-11}
        & \emph{Overall}\,(236) & 0.21~(49) & 0~(0) & 0.65~(154) & 0.65~(154) & \textbf{1.0~(236)} & 0~(0) & 0.72~(171) & 0.56~(131) & 0.89~(211) \\
        \midrule
        \multirow{5}{*}{\shortstack[l]{Code\\Ctx.\\Drift}}
        & \textsc{Ubuntu}\,(42) & 0~(0) & 0.17~(7) & 0.60~(25) & 0.45~(19) & \textbf{1.0~(42)} & 0.64~(27) & 0.60~(25) & 0~(0) & 0.93~(39) \\
        & \textsc{Fedora}\,(68) & 0~(0) & 0.12~(8) & 0.54~(37) & 0.57~(39) & \textbf{1.0~(68)} & 0.60~(41) & 0.75~(51) & 0~(0) & 0.90~(61) \\
        & \textsc{SUSE}\,(50) & 0~(0) & 0.06~(3) & 0.36~(18) & 0.26~(13) & \textbf{1.0~(50)} & 0.32~(16) & 0.38~(19) & 0~(0) & 0.68~(34) \\
        & \textsc{Debian}\,(36) & 0~(0) & 0.03~(1) & 0.56~(20) & 0.58~(21) & \textbf{1.0~(36)} & 0.19~(7) & 0.64~(23) & 0~(0) & 0.94~(34) \\
        \cmidrule(lr){2-11}
        & \emph{Overall}\,(196) & 0~(0) & 0.10~(19) & 0.51~(100) & 0.47~(92) & \textbf{1.0~(196)} & 0.46~(91) & 0.60~(118) & 0~(0) & 0.86~(168) \\
        \midrule
        \multirow{5}{*}{\shortstack[l]{Config.\\+\\Code\\Ctx.\\Drift}}
        & \textsc{Ubuntu}\,(15) & 0~(0) & 0~(0) & 0.07~(1) & 0.07~(1) & \textbf{1.0~(15)} & 0~(0) & 0.07~(1) & 0~(0) & 0.80~(12) \\
        & \textsc{Fedora}\,(27) & 0~(0) & 0~(0) & 0.19~(5) & 0.22~(6) & \textbf{1.0~(27)} & 0~(0) & 0.56~(15) & 0~(0) & 0.85~(23) \\
        & \textsc{SUSE}\,(34) & 0~(0) & 0~(0) & 0.29~(10) & 0.18~(6) & \textbf{1.0~(34)} & 0~(0) & 0.29~(10) & 0~(0) & 0.74~(25) \\
        & \textsc{Debian}\,(29) & 0~(0) & 0~(0) & 0.52~(15) & 0.55~(16) & \textbf{1.0~(29)} & 0~(0) & 0.62~(18) & 0~(0) & 0.97~(28) \\
        \cmidrule(lr){2-11}
        & \emph{Overall}\,(105) & 0~(0) & 0~(0) & 0.30~(31) & 0.28~(29) & \textbf{1.0~(105)} & 0~(0) & 0.42~(44) & 0~(0) & 0.84~(88) \\
        \bottomrule
    \end{tabular*}
\end{table}

\textit{Pairs with Configuration Option Drift (236).}
In this category, \tool achieves an SR of 1.0 (236), outperforming the general-purpose agents, \textsc{Claude Code} 0.65 (154) and \textsc{Codex} 0.65 (154), by 1.5$\times$.
\textsc{SyzDirect} migrates none of these pairs, and \textsc{SyzBridge} reaches only 0.21 (49), so \tool is 4.8$\times$ more effective than the stronger kernel-oriented baseline.
This gap results from incomplete configuration option drift adaptation; \ie \textsc{SyzDirect} does not adapt the downstream build configuration, and \textsc{SyzBridge} prunes initialization routines without tracing the retained routines to the required configuration options.
General-purpose agents can identify dependent configuration options from error feedback, but their analysis often focuses on configuration options directly implicated by the current error, potentially overlooking cascading dependencies among resources.
\tool instead recovers the full dependency chain from PoC resources to kernel configuration options through the configuration options adaptation module, so the required {resources} are available before the syscall sequence runs.

\textit{Pairs with Code Context Drift (196).}
In this category, \tool achieves an SR of 1.0 (196), outperforming \textsc{Claude Code} 0.51 (100) by 2.0$\times$ and \textsc{Codex} 0.47 (92) by 2.1$\times$.
\textsc{SyzBridge} migrates none of these pairs, and \textsc{SyzDirect} reaches only 0.097 (19), so \tool is 10.3$\times$ more effective than the stronger kernel-oriented baseline.
\textsc{SyzBridge} leaves code context drift outside its scope, and \textsc{SyzDirect} searches for a triggering syscall sequence only after the target code is reachable, without diagnosing how downstream code context drift alters the original triggering path.
General-purpose agents can edit the PoC, but they lack a comparison of upstream and downstream execution traces and therefore often fail to localize the divergence.
\tool instead localizes the divergence, and repairs the PoC through the iterative runtime state driven PoC migration module.

\textit{Pairs with Both Kinds of Drift (105).}
In this category, kernel-oriented approaches migrate none of the pairs, while \textsc{Claude Code} and \textsc{Codex} reach an SR of only 0.30 (31) and 0.28 (29).
In contrast, \tool achieves an SR of 1.0 (105), 3.4$\times$ and 3.6$\times$ higher than the two agents, respectively.
These pairs expose configuration option drift first and code context drift only after the required configuration options are enabled, so fixing either obstacle alone is insufficient.
The two kernel-oriented approaches each address only one kind of drift. 
The agents can attempt both, but do not systematically trace resource requirements to configuration options ($S_2$) and modify the syscall sequence without observing runtime state ($S_3$), so they often resolve only one type of drift.
\tool instead chains the configuration options adaptation module with the iterative runtime state driven PoC migration module, returning to the configuration options adaptation module when later diagnosis shows that additional resources must be prepared.
This result indicates that intersection pairs require coordinating full adaptation of configuration option drift and PoC repair rather than applying either in isolation.

\textit{Pairs That \tool Fails to Migrate (34).}
Although \tool succeeds on most migration pairs, it fails to migrate the remaining 34 of the 361 pairs within the \todo{1.5}-hour budget.
To better understand these failures, we conducted an in-depth analysis, and identified two key limitations of the iterative runtime state driven PoC migration module.
First, the PoC repair agent tends to hand-write kernel data structures instead of including the kernel headers that define them (\eg \code{\#include <linux/if\_packet.h>}), and it does not check the return values of the initialization syscalls that later calls depend on.
The hand-written structures therefore disagree with the definitions in those headers, and a failed initialization is ignored, so the PoC fails in user space before reaching the vulnerable kernel path, and dozens of subsequent candidate PoCs repeat the same error.
The runtime state diagnosis agent nevertheless attributes this divergence to kernel behavior, such as structural packet drops or an unreachable vulnerable path, and later repairs continue to chase this misdiagnosed cause.
Second, once \tool concludes that the vulnerability cannot be triggered on the downstream kernel, the PoC repair agent stops searching for an alternative triggering path.
The loop keeps running until the time budget is exhausted, but the remaining iterations produce no further repairs.
Nevertheless, once code context drift invalidates the upstream PoC, only further iterations of this loop yield a triggering PoC.

%% file: src/ch05-evaluation2.tex

\subsection{Ablation Study (RQ2)}

To assess the contribution of each key component, we construct four ablated variants of \tool; \ie
(1)~w/o $M_1$ removes configuration options adaptation (Sec.~\ref{sec:dependency-reasoning}). Kernel configuration dependencies required by the PoC are not automatically inferred, so the resources referenced by some syscalls cannot be initialized.
(2)~w/o $M_2$ removes the experience-derived skill guidance from QEMU settings adaptation (Sec.~\ref{sec:skill-generalization}). The refine agent still diagnoses boot failures and refines \textsc{QEMU} settings, but the skill bank is removed, so the agent may repeatedly investigate similar mismatches without reusing prior experience.
(3)~w/o $M_3$ removes iterative runtime state driven PoC migration (Sec.~\ref{sec:poc-migration}). The original upstream PoC is executed directly on the downstream kernel without divergence localization, runtime state diagnosis, and PoC repair.
(4)~w/ \textsc{Grok} replaces the backbone LLM with \todo{\textsc{Grok 4.6}}~\cite{Grok46} to evaluate generalizability of \tool across LLMs.

\textbf{Overall Results.}
As shown in Table~\ref{tab:comparison}, removing any of the three modules degrades the SR of \tool,~confirming that each module is necessary.
When configuration options adaptation is disabled (w/o $M_1$), the overall SR~falls to 0.25 (91), and migration fails entirely on all 236 \mbox{\emph{Config.\ Drift}} pairs and all 105 intersection pairs.
In contrast,~on~\mbox{\emph{Code Ctx.\ Drift}} pairs, where the configuration options does not need adaptation, w/o $M_1$ still reaches 0.46 (91).
Thus, $M_1$ is indispensable for pairs blocked by configuration option drift, while removal is less severe when only code context changed.

When the skill bank of the QEMU settings adaptation is disabled (w/o $M_2$), only the refine agent remains, and the overall SR falls to 0.68 (245).
The drop is smaller than those of w/o $M_1$ and w/o $M_3$.
On \mbox{\emph{Config.\ Drift}}, \mbox{\emph{Code Ctx.\ Drift}}, and the intersection, w/o $M_2$ still reaches 0.72 (171), 0.60 (118), and 0.42 (44), respectively.
Without experience guidance, the refine agent repeatedly investigates similar mismatches, so QEMU settings adaptation becomes inefficient, and PoC migration often fails to complete within the time budget.

When iterative runtime state driven PoC migration is disabled (w/o $M_3$), the overall SR falls to 0.36 (131), and migration fails entirely on all 196 \mbox{\emph{Code Ctx.\ Drift}} pairs and all 105 intersection pairs.
In contrast, on \mbox{\emph{Config.\ Drift}} pairs, where the PoC does not need repair, w/o $M_3$ still reaches 0.56 (131).
Thus, $M_3$ is indispensable for migration blocked by code context drift, while its removal is less severe when only configuration option drift is present.

Substituting the backbone with \todo{\textsc{Grok 4.6}} (w/ \textsc{Grok}) reduces SR by 0.10 on the full dataset (\emph{All}), 0.11 on \mbox{\emph{Config.\ Drift}}, 0.14 on \mbox{\emph{Code Ctx.\ Drift}}, and 0.16 on their intersection. Despite these reductions, \tool retains SRs of 0.81, 0.89, 0.86, and 0.84, respectively, suggesting that it remains effective with an alternative backbone model.

%% file: src/ch05-evaluation3.tex

\subsection{Usefulness Evaluation (RQ3)}

\subsubsection{Migrating PoCs on the Latest Downstream Kernels.} 

Beyond the evaluation dataset, we further assess the practical usefulness of \tool on the latest kernels of the four downstream distributions, \ie \textsc{Ubuntu}, \textsc{Fedora}, \textsc{SUSE}, and \textsc{Debian}.
Taking the upstream vulnerabilities collected in our preliminary study (Sec.~\ref{sec:groundtruth-construction}) as inputs, we use \textsc{FIRE}~\cite{feng2024fire}, a recurring vulnerability detector, to locate their recurring instances on these latest downstream kernels, finding 30 on \textsc{Ubuntu}, 22 on \textsc{Fedora}, 47 on \textsc{SUSE}, and 30 on \textsc{Debian}, respectively.
We then apply \tool to migrate the corresponding upstream PoCs to the matching downstream kernels.
It successfully uncovers 15, 1, 11, and 15 previously unreported downstream impacts on \textsc{Ubuntu}, \textsc{Fedora}, \textsc{SUSE}, and \textsc{Debian}, respectively (42 in total), which have been reported to and confirmed by developers, confirming its practical usefulness.

\subsubsection{Using Migrated PoCs in Patch Migration}

In addition, as an important prerequisite for automated patch migration, PoC adapted to downstream kernel can provide reliable evidence of vulnerability triggering to guide patch adaptation and validate the effectiveness of migrated patches. Let $p^{\uparrow}$ denote the original upstream PoC and $p^{\downarrow}$ the PoC that \textsc{DriftKaller} successfully migrated to the target kernel. Existing patch migration approaches typically use $p^{\uparrow}$~as~auxiliary evidence. When \mbox{\emph{Config.\ Drift}} and \mbox{\emph{Code Ctx.\ Drift}} exist between upstream and downstream kernels, $p^{\uparrow}$ may fail to establish the vulnerability-triggering conditions on downstream kernels, thereby compromising the effectiveness of patch migration. We therefore evaluate whether using $p^{\downarrow}$ instead improves patch migration. Specifically, we adopt \textsc{PortGPT}~\cite{PortGPT2026}, a state-of-the-art LLM-based approach to automated patch backporting. \textsc{PortGPT} leverages LLMs to analyze \textsc{Git} commit histories and trace the code evolution of functions affected by patch hunks and their internal variables, thereby adapting upstream patches to target kernels. Although \textsc{PortGPT} achieves high success rates in patch migration across upstream kernel versions, its effectiveness in patch migration from upstream to downstream kernels has not been extensively evaluated (only 16 migration pairs were evaluated, of which 10 were successfully migrated).

\textbf{Experimental Setup.} We replace the \textsc{GPT-4o}~\cite{GPT4oSystemCard} originally used by \textsc{PortGPT}~\cite{PortGPT2026} with \textsc{DeepSeek-V4-Flash}~\cite{DeepSeek}, the same backbone LLM used by \textsc{DriftKaller}. Across the four downstream distributions, we restrict both controlled experiments to the 327 PoC  migration pairs for which \textsc{DriftKaller} successfully migrated $p^{\uparrow}$ to the target kernel~(Table~\ref{tab:comparison}); \ie $\mathit{Exp.}$~(1) we run \textsc{PortGPT} using the configuration options adapted by \textsc{DriftKaller} with $p^{\uparrow}$ as auxiliary evidence; $\mathit{Exp.}$~(2) we keep the configuration options from  $\mathit{Exp.}$~(1), and use $p^{\downarrow}$ in place of $p^{\uparrow}$. We adopt the patch migration success rate (SR) as the evaluation metric, defined as the fraction of evaluated vulnerability instances for which patches are successfully migrated in each distribution. In both experiments, we use $p^{\downarrow}$ to validate the patch. A patch migration is considered successful if the migrated patch can be successfully applied to the downstream kernel and $p^{\downarrow}$ no longer triggers the target vulnerability in any of five runs on the patched kernel.

\textbf{Patch Migration Results.} As shown in Table~\ref{tab:patch-migration-counts}, $\mathit{Exp.}$~(1) achieves patch migration success rates of only 67.9\%, 55.0\%, 60.3\%, and 64.3\% on \textsc{Ubuntu}, \textsc{Fedora}, \textsc{SUSE}, and \textsc{Debian}, respectively. By examining the LLM reasoning trajectories, we observe that \textsc{PortGPT} refers to $p^{\uparrow}$ during patch adaptation to understand the vulnerability-triggering conditions and guide its reasoning about the required fix. However, due to \mbox{\emph{Config.\ Drift}} and \mbox{\emph{Code Ctx.\ Drift}} between upstream and downstream kernels, the vulnerability-triggering conditions reflected in $p^{\uparrow}$ may no longer hold on downstream kernels, thereby misleading the LLM's reasoning about downstream vulnerability-triggering conditions and the corresponding patch adaptation. In contrast, $\mathit{Exp.}$~(2) uses $p^{\downarrow}$ to provide \textsc{PortGPT} with vulnerability-triggering evidence consistent with the actual behavior of downstream kernels. Compared with $\mathit{Exp.}$~(1), $\mathit{Exp.}$~(2) achieves patch migration success rates of 95.2\%~($1.40\times$), 88.0\%~($1.60\times$), 82.2\%~($1.36\times$), and 95.7\%~($1.49\times$) on \textsc{Ubuntu}, \textsc{Fedora}, \textsc{SUSE}, and \textsc{Debian}, respectively, with an average relative improvement of 46.3\%. These results demonstrate that \textsc{DriftKaller} not only effectively verifies the triggerability of upstream vulnerabilities on downstream kernels, but also enhances the effectiveness of subsequent automated patch migration, further demonstrating its practical usefulness.

\begin{table}[!t]
    \centering
    \caption{Patch migration success rates of \textsc{PortGPT}~\cite{PortGPT2026} with original ($p^{\uparrow}$) and migrated ($p^{\downarrow}$) PoCs.}
    \label{tab:patch-migration-counts}
    \small
    \renewcommand{\arraystretch}{1.05}
    \begin{tabular*}{\linewidth}{@{\extracolsep{\fill}}l*{4}{c}@{}}
        \toprule
        \textbf{Experiment} & \textsc{Ubuntu} & \textsc{Fedora} & \textsc{SUSE} & \textsc{Debian} \\
        \midrule
        $\mathit{Exp.}$~(1)~$p^{\uparrow}$ & 67.9\%~(57/84) & 55.0\%~(55/100) & 60.3\%~(44/73) & 64.3\%~(45/70) \\
        $\mathit{Exp.}$~(2)~$p^{\downarrow}$ & \textbf{95.2\%~(80/84)} & \textbf{88.0\%~(88/100)} & \textbf{82.2\%~(60/73)} & \textbf{95.7\%~(67/70)} \\
        \bottomrule
    \end{tabular*}
\end{table}

\subsection{Cost Analysis (RQ4)}

We compare the average token consumption of \tool against \textsc{Claude Code}~\cite{ClaudeCode} and \textsc{Codex}~\cite{Codex} on our evaluation dataset.
As shown in Table~\ref{tab:cost}, \tool consumes 7.74M tokens per migration task on average, compared with 12.48M for \textsc{Codex} and 14.63M for \textsc{Claude Code}.
Thus, \tool uses 38\% fewer tokens than \textsc{Codex} and 47\% fewer tokens than \textsc{Claude Code}.
The reduction comes from reusable diagnostic knowledge; \ie the skill bank guides QEMU settings adaptation so the refine agent does not re-investigate similar boot failures from scratch, and the global resource-config mpping avoids repeated resource-to-configuration tracing on each pair.

\begin{table}[t]
    \centering
    \caption{Average total token consumption per migration task.}
    \label{tab:cost}
    \small
    \setlength{\tabcolsep}{6pt}
    \begin{tabular}{lccc}
        \toprule
        & \textsc{Claude Code}~\cite{ClaudeCode} & \textsc{Codex}~\cite{Codex} & \textbf{\tool} \\
        \midrule
        Avg.\ Tokens & 14.63M & 12.48M & \textbf{7.74M} \\
        \bottomrule
    \end{tabular}
\end{table}

%% file: src/ch06-discussion.tex

\section{Limitation}
\label{sec:limitation}

First, \tool assumes that PoCs are generated by \textsc{Syzkaller}, and relies on its initialization routines templates to build the \emph{global resource-config mapping}. Manually written PoCs with different structures may not benefit from this mapping. However, the vast majority of publicly available kernel PoCs are produced by \textsc{syzbot}, making this a reasonable assumption in practice.
Second, our evaluation covers four major distributions (\ie \textsc{Ubuntu}, \textsc{Fedora}, \textsc{SUSE}, and \textsc{Debian}). Other downstream kernels, such as Android kernels or embedded Linux variants, may exhibit different customization patterns. However, these four distributions represent the dominant enterprise and desktop deployment scenarios.
Third, \tool assumes the \textsc{QEMU}-based host--guest architecture used by \textsc{Syzkaller} for kernel testing. Other virtualization platforms or bare-metal environments are not directly supported. However, \textsc{QEMU} is the standard testing platform for \textsc{Syzkaller}, and covers the common kernel testing workflow.

%% file: src/ch07-conclusion.tex

\section{Conclusions}
\label{sec:conclusion}

We conduct a preliminary study on \todo{361} PoC migration pairs  from four Linux distributions, and analyze the stages and root causes of failed PoC migrations. To address these failures, we propose \tool, a multi-agent framework for Linux kernel PoC migration, which demonstrates its effectiveness and generality through our extensive evaluation and further uncovers and confirms \todo{42} previously unreported downstream impacts of known upstream vulnerabilities, \todo{and improves \textsc{PortGPT}'s patch migration success rate by 46.3\% on average through its migrated PoCs.} The source code of \tool is available in our artifact repository~\cite{DriftKallerArtifact}.